%% file: main.tex
\documentclass[lettersize,journal]{IEEEtran}
\input{preamble_ieee}
\hypersetup{pdftitle={Compact-Address SELECT Circuits on Lattices via Coordinate Factorization},
  pdfauthor={Yumin Zhu and Wei Zi}}
\begin{document}
\title{Compact-Address SELECT Circuits on Lattices via Coordinate Factorization}
\author{Yumin Zhu\textsuperscript{1}, Wei Zi\textsuperscript{1} and Shuai Yang\textsuperscript{*}%
  \thanks{\textsuperscript{1}Yumin Zhu and Wei Zi contributed equally to this work.}%
  \thanks{Yumin Zhu is with the School of Cyberspace Security, Hangzhou Dianzi
  University, Hangzhou, China
  \mbox{(e-mail: \href{mailto:zhuyumin36@gmail.com}{zhuyumin36@gmail.com})}.}%
  \thanks{Wei Zi is with the Quantum Science Center of Guangdong-Hong Kong-Macao
  Greater Bay Area, Shenzhen, China
  \mbox{(e-mail: \href{mailto:ziwei.quantum@outlook.com}{ziwei.quantum@outlook.com})}.}
  \thanks{Shuai Yang is with the School of Cyberspace Security, Hangzhou Dianzi
  University, Hangzhou, China
  \mbox{(e-mail: \href{mailto:yangshuai24@hdu.edu.cn}{yangshuai24@hdu.edu.cn})}.}
  }
\maketitle
\begin{abstract}
Qubitized simulation of lattice Hamiltonians uses block encodings built
from local Pauli terms. A SELECT oracle coherently applies the Pauli term
specified by a quantum address. On nearest-neighbor hardware, the
selected term may act far from the address register, and distributing
the full address to every cell duplicates both storage and comparison
work. Our circuit decodes each lattice coordinate separately and uses
measurement-assisted fanout to share the resulting flags. Each cell
combines its coordinate flags with a term-type flag to control the local
Pauli operation. For bounded-range, spatially indexed Pauli families with
a fixed number of term types on balanced lattices of fixed dimension
$d\geq 2$, the exact nearest-neighbor dynamic Clifford+$T$ construction has
circuit depth $O(\log\log N)$ and reserves $O(N)$ ancillary sites for
$N$ coordinate--type slots. With arbitrary exact single-qubit gates, the
circuit depth is $O(1)$. These bounds show how coordinate sharing can
limit the depth overhead of repeated SELECT oracle calls in qubitized
walks while keeping the ancillary-site budget linear.
\end{abstract}
\input{sections/01_introduction}
\input{sections/02_model}
\input{sections/03_construction}
\input{sections/06_discussion}

\section*{Acknowledgments}
The authors used OpenAI Codex to assist with revising the manuscript
text and LaTeX formatting, updating figure labels and layout, and editing
code used to prepare and check the manuscript and its figures.

\bibliographystyle{IEEEtran}
\IEEEtriggeratref{24}
\bibliography{ref}
\end{document}


\maketitle
Cross-references without an S prefix refer to the main article.
Citations use the reference list below. As in the main article, logarithms
in asymptotic resource bounds are clipped at one. \Cref{sec:finite-size} gives the
finite-size budgets, and \cref{supp:layout-details} gives the layout and
resource derivations for the main construction.
\Cref{sec:finite-compilation} defines the square-lattice Heisenberg
benchmark and compares its SELECT circuits. \Cref{sec:dynamic-instance}
details measurement-assisted compilation and timing, and
\cref{sec:matched-single-site} reports the matched single-site comparison.
\Cref{supp:walk-proofs} derives the block encoding, controlled walk, and
energy-estimation bounds.

\input{supplement/sections/patches}
\input{supplement/sections/two_type_budget}
\input{supplement/sections/comparison}
\input{supplement/sections/layout_details}
\input{supplement/sections/finite_compilation}

\input{supplement/sections/dynamic_instance}
\input{supplement/sections/matched_compilation}
\input{supplement/sections/walk_proofs}
\bibliographystyle{IEEEtran}
\bibliography{ref}

%% file: preamble_ieee.tex
\usepackage{amsmath,amssymb,amsthm,mathtools,bm}

\usepackage{booktabs,array,tabularx,multirow,float}
\usepackage{enumitem}
\usepackage{microtype}
\usepackage{xcolor,graphicx}
\graphicspath{{figures/}}
\usepackage{cite}
\usepackage{stfloats}
\usepackage{tikz}
\usetikzlibrary{arrows.meta,calc,positioning,fit,decorations.pathreplacing}
\usepackage[hidelinks,hypertexnames=false]{hyperref}

\usepackage[nameinlink,capitalise]{cleveref}
\crefname{equation}{Eq.}{Eqs.}
\Crefname{equation}{Eq.}{Eqs.}
\crefname{section}{Section}{Sections}
\Crefname{section}{Section}{Sections}
\crefname{figure}{Fig.}{Figs.}
\Crefname{figure}{Fig.}{Figs.}

\newcolumntype{P}[1]{>{\raggedright\arraybackslash}p{#1}}
\newcolumntype{Y}{>{\raggedright\arraybackslash}X}

\newtheorem{theorem}{Theorem}[section]
\newtheorem{lemma}[theorem]{Lemma}
\newtheorem{corollary}[theorem]{Corollary}

\theoremstyle{definition}
\newtheorem{definition}[theorem]{Definition}

\theoremstyle{remark}
\newtheorem{remark}[theorem]{Remark}

\newcommand{\ket}[1]{\lvert #1\rangle}

\newcommand{\proj}[1]{\lvert #1\rangle\!\langle #1\rvert}

\newcommand{\SELECT}{\mathsf{SELECT}}

\newcommand{\MCT}{\mathsf{MCT}}

\newcommand{\Dfull}{D_{\mathrm{full}}}
\newcommand{\Tcount}{T_{\mathrm{count}}}
\newcommand{\Tdepth}{T_{\mathrm{depth}}}
\newcommand{\Qanci}{Q_{\mathrm{anci}}}

\newcommand{\onehot}{\operatorname{onehot}}

%% file: sections/01_introduction.tex
\section{Introduction}
\label{sec:introduction}

\IEEEPARstart{A}{lattice} spin Hamiltonian is a sum of local terms, such as couplings
between neighboring spins and fields acting on individual sites. At
each walk step, a qubitized simulation calls a SELECT oracle to
coherently apply the Pauli term specified by a quantum address
\cite{ChildsWiebe2012LCU,LowChuang2019Qubitization,Gilyen2019QSVT}.
The selected term can act on just a few neighboring spins far from
the address register. On nearest-neighbor hardware, the circuit must
deliver coherent control to those spins while limiting both depth and
ancillary space.

Existing SELECT circuits trade selection depth against the space needed to identify the target term. Unary iteration generates term flags sequentially, whereas threaded traversal shortens the sequential search by giving each thread a coherent copy of the address \cite{Babbush2018ElectronicSpectra,Yoshioka2024Crossover}. Other constructions achieve shallow selection under abstract connectivity or with control bits supplied at the input (\cref{tab:depth-baselines}). On a nearest-neighbor lattice, mid-circuit measurements and classical feedforward can distribute a control bit along a path in constant circuit depth \cite{BaumerWoerner2025LongRange}. Distributing the full address to every cell, however, duplicates storage and comparison work. Every cell in a row tests the same row coordinate, and every cell in a column tests the same column coordinate.

\begin{figure*}[t]
\centering\includegraphics[width=.94\linewidth]{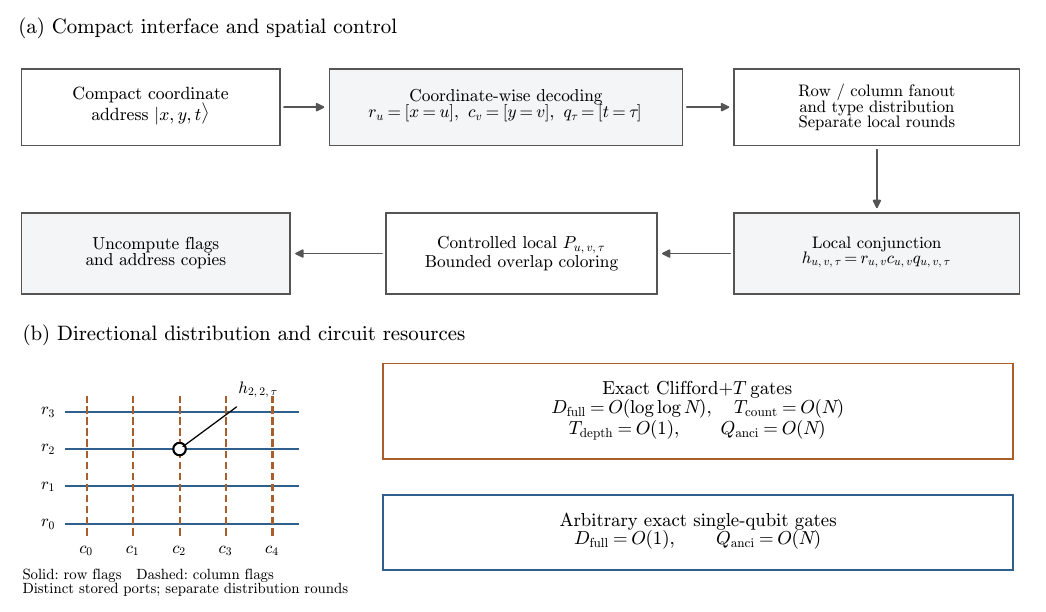}
\caption{(a) The circuit decodes the coordinates and type, distributes their
flags, combines them to control the Pauli operations, and uncomputes the
flags. (b) The row flags (solid blue) and column flags (dashed orange)
meet near the selected term. The two directions use separate rounds
and distinct flag ports, so they can reuse crossing sites.}
\label{fig:overall}
\end{figure*}

Our circuit tests each row coordinate once and shares the resulting
flag along that row. It does the same for each column. Each cell
combines its coordinate and type flags to control the local operation
(\cref{fig:overall}). For fixed dimension and term-type count, distributing the flags,
applying local controls, and clearing
distributed and local flags take constant depth. In Clifford+$T$,
the size-dependent depth comes from computing and clearing the
coordinate flags at the decoders.

\begin{table*}[!t]
\centering
\caption{Representative circuit depths and ancillary space. The comparison
uses $N$ indexed entries and data-register width $n$. Space counts logical
ancillary qubits in the abstract-connectivity rows and reserved lattice
sites in the nearest-neighbor row. A dash denotes unreported workspace.}
\label{tab:depth-baselines}
\normalsize
\begin{tabularx}{\textwidth}{@{}P{.25\textwidth}P{.20\textwidth}P{.14\textwidth}Y@{}}
\toprule
Method & Circuit depth & Ancillary space & Implementation conditions\\
\midrule
Product unitary memory \cite{ZhangLiYuan2022PUM} &
$O(\log(nN))$ & $O(nN)$ & Compact address, abstract tree routing and cleanup\\
Pauli-string SELECT circuit \cite{ZhangYuan2024Access} &
$O(\log(nN))$ & $\Theta(nN)$ & Compact address, abstract connectivity, Clifford+$T$\\
Check-vector SELECT circuit \cite{DellaChiara2025LCU} &
One CNOT layer and one CZ layer & --- & PREPARE supplies $2n$ check bits. Compact-address conversion and PREPARE are separate\\
Clean-ancilla indicator SELECT circuit, adapted from Low \emph{et al.} \cite{LowKliuchnikovSchaeffer2024Lookup} &
$O(\log N\,\log\log N)$ & $O(N)$ & Two calls to the indicator with clean ancillas, abstract connectivity, bounded overlap\\
This work, Clifford+$T$ &
$O(\log\log N)$ & $O(N)$ & Balanced lattice, localized compact address, nearest-neighbor dynamic circuit including preparation and cleanup\\
\bottomrule
\end{tabularx}
\end{table*}

In Table~\ref{tab:depth-baselines}, each of the $N$ coordinate--type slots
has one indexed entry, including any boundary identity slots. A construction
that covers every $a$-bit address uses $2^a$ entries. For the compact
coordinate address in Section~\ref{sec:setting}, $2^a=\Theta(N)$ at fixed
dimension, so binary padding leaves the asymptotic entries unchanged.

\noindent The main contributions of this work are as follows:
\begin{itemize}[label=\(\bullet\),leftmargin=1.25em,labelsep=.45em,itemsep=1pt,topsep=1pt]
\item For single-site selection on an $L\times L$ lattice, our fixed-port circuit replaces $L^2$
full-address tests with $2L$ coordinate tests and one conjunction per
cell in the forward pass. Existing dynamic fanout and multi-control
circuits \cite{BaumerWoerner2025LongRange,Zi2026HammingWeight,Tserkis2026MCT}
supply the primitives. Our layout puts decoder outputs at
ordered boundary ports, delivers the flags to fixed data sites, and
clears the workspace after selection.

\item For bounded-range Pauli families with a fixed number of term types on
balanced lattices of fixed dimension $d\ge2$, the circuit reserves
$O(N)$ ancillary sites in both gate models, where $N$ is the number of coordinate--type slots.
With arbitrary exact single-qubit rotations, the circuit has constant
depth. In exact Clifford+$T$, it has depth $O(\log\log N)$, uses
$O(N)$ $T$ gates, and has constant $T$-depth.

\end{itemize}

%% file: sections/02_model.tex
\section{Model and main result}
\label{sec:setting}

We specify how the coordinates and term type in a localized compact
address identify a bounded-range Pauli term and which operations the
nearest-neighbor dynamic circuit can use. We then define exact implementation of the SELECT oracle
in each measurement branch and state the bounds on circuit depth,
$T$-gate resources, and reserved ancillary sites in two dimensions.

\subsection{Bounded-range Pauli terms and hardware connectivity}
Each Pauli term is assigned to an anchor on the logical grid and acts
only on data qubits within a fixed graph distance of that anchor. For
example, a nearest-neighbor bond term acts on the data qubits at its
anchor and at an adjacent site. The edges of the hardware grid specify
which pairs of qubits can undergo a direct two-qubit gate, thereby
determining the hardware connectivity. The data qubits on which the
selected term acts may be far from the address register, so the SELECT
circuit must route coherent control to them along the available
hardware edges.

\subsection{Spatially indexed operator families}

Fix an integer \(d\ge2\) that does not scale with the problem size.  Let
\begin{equation}
  \Lambda=\prod_{\mu=1}^{d}\{0,1,\ldots,L_\mu-1\}
  \label{eq:lattice}
\end{equation}
be the rectangular logical lattice. An \emph{anchor} is a point of $\Lambda$.
Each anchor corresponds to a constant-size hardware block called a
\emph{cell} or supertile. This block contains the local data qubits,
control ports, and workspace. A \emph{hardware site},
or site, is one position on the hardware grid. For a set \(\mathcal T\) of \(s=O(1)\)
term types, a \emph{slot} is a pair \((\bm{x},\tau)\in\Lambda\times\mathcal T\), so
\begin{equation}
  N=s|\Lambda|=s\prod_{\mu=1}^{d}L_\mu.
  \label{eq:number-slots}
\end{equation}
An address slot may carry the identity to handle boundaries or padding.
The slot count \(N\) includes these entries.

\begin{definition}[Spatially indexed Pauli family]
\label[definition]{def:spatial-family}
A family \(\{P_{\bm{x},\tau}\}\) is \((d,s,q,\rho,\chi)\)-spatially indexed when the following hold.
\begin{enumerate}[label=(\roman*)]
  \item \(P_{\bm{x},\tau}\) is a signed Pauli operator, possibly \(I\), acting on at most \(q=O(1)\) data qubits.
  \item Its support lies within anchor-lattice graph distance \(\rho=O(1)\) of the anchor \(\bm{x}\).
  \item Data sites, term-control sites, and the short local tracks used to control the support have constant density in an \(O(1)\)-thickening of \(\Lambda\).
  \item The graph in which two slots are adjacent when their compiled controlled-Pauli gates share a quantum site has a known coloring with \(\chi=O(1)\) colors.
\end{enumerate}
The constants \(s,q,\rho,\chi\) may affect hidden constants but do not grow with \(N\).
\end{definition}

Each local gate footprint meets only footprints anchored within a fixed
distance. With a fixed number of term types per anchor, the conflict graph
has maximum degree $\Delta=O(1)$, and greedy coloring gives
$\chi\leq\Delta+1=O(1)$.

The compact address consists of binary coordinate registers \(a^{(\mu)}\)
and a constant-size type register \(t\), with total width
$a=\sum_\mu\lceil\log_2 L_\mu\rceil+\lceil\log_2s\rceil$.
Let \(\mathcal J_P\subseteq\{0,1\}^a\) be the set of valid encoded
coordinate and type labels. The oracle is
\begin{equation}
  \begin{aligned}
  \SELECT_P
  &=\sum_{\bm{x}\in\Lambda}\sum_{\tau\in\mathcal T}
     \proj{\bm{x},\tau}\otimes P_{\bm{x},\tau}\\
  &\quad+\sum_{z\in\{0,1\}^a\setminus\mathcal J_P}\proj z\otimes I.
  \end{aligned}
  \label{eq:spatial-select}
\end{equation}

Quantum lookup and quantum random access memory (QRAM) provide related coherent addressing interfaces \cite{ZhuSundaramLow2025Lookup,Cesa2026ResourceStateQRAM,XuEtAl2023QRAM}. For example, Li \emph{et al.} describe Stab-QRAM for affine Boolean data~\cite{LiEtAl2026StabQRAM}. Here the address specifies a local operator acting on the data register.

\begin{remark}[Why the overlap coloring is needed]
The circuit schedules all controlled operations in advance because the
address can be in superposition and the active flag stays coherent.
Even on an all-to-all device, operations that share a qubit occupy
separate layers. Thus $\chi$ counts color rounds for the compiled
circuit and is independent of the active address.
\end{remark}

\subsection{Local dynamic circuits}
\label{sec:dynamic-model}

Logical qubits occupy a constant-density $d$-dimensional cubic
hardware grid. Its dimension matches that of $\Lambda$ in the
construction. For $d>2$ the directional distributions use this grid
while coordinate decoders occupy two-dimensional regions.  Within each layer, two-qubit gates act on disjoint nearest-neighbor edges.  A \emph{dynamic} circuit additionally permits:
\begin{itemize}
  \item single-qubit Pauli-basis measurement;
  \item reset of a measured qubit to \(\ket{0}\);
  \item polynomial-time classical processing of all previous measurement outcomes; and
  \item later gates and measurement bases selected by that classical record.
\end{itemize}

An elementary CNOT acts on neighboring qubits. Remote control uses
ancillary qubits, local gates, mid-circuit measurements, and classical
feedforward.

Experiments have demonstrated dynamic circuits and long-range operations with mid-circuit measurements and feedforward \cite{Corcoles2021Dynamic,BaumerEtAl2024LongRange}. Related constructions use feedforward for shallow state preparation \cite{BuhrmanEtAl2024FeedForward,Yeo2025Uncompress} and local dynamic circuits for depth compression \cite{HallGoiporiaRines2026Compression}.

As in Rosenbaum's CCNTC model~\cite[Definition~2.3]{Rosenbaum2013NearestNeighbor},
the classical controller can use measurement outcomes from across the
lattice to select the next layer.
We count the quantum layers for measurements and feedforward-selected corrections, including the Pauli corrections in measurement-based fanout \cite{BaumerWoerner2025LongRange}. The depth measure excludes classical processing and communication.
When both are fast relative to a measurement-and-correction round,
the quantum-layer count can approximate execution time under
comparable layer durations.

For a compiled circuit, execution time can be estimated by replaying
the gate and measurement dependencies with operation durations and an
extra delay on each measurement-to-correction edge. Supplemental Sec.~S5.6 tests uniform delays, including a charge equal to
the layout diameter. Sec.~S6.3 uses fixed delays and edge-specific
Manhattan distances. Sec.~S7 replays the two schedules on the common
measurement-assisted grid.

We distinguish two exact gate models.
\begin{description}[leftmargin=1em,style=nextline]
  \item[Arbitrary single-qubit gates] The elementary gates are arbitrary single-qubit gates and nearest-neighbor CNOT or CZ gates. Each is exact and has unit cost. Single-qubit gate parameters may depend on the input size. A constant number of these gates suffices to decompose any nearest-neighbor two-qubit gate exactly, so the depth convention agrees with that of the multi-input AND circuit in Ref.~\cite{Zi2026HammingWeight} up to a constant factor.

  \item[Exact Clifford+\(T\) gates] The elementary gates are single-qubit Clifford, \(T\), and \(T^\dagger\) gates and nearest-neighbor two-qubit Clifford gates.
\end{description}
Both models implement Toffoli with a constant-size exact circuit.
We report \(T\)-counts for circuits expressed in Clifford+\(T\).

All ancillary qubits start in \(\ket{0}\). The circuit prepares its
Bell pairs, Greenberger--Horne--Zeilinger (GHZ) states, and cluster
states within the stated depth and space bounds. The Clifford+\(T\)
counts refer to logical gates. Fault-tolerant costs also depend on
code distance, syndrome cycles, and magic-state supply.

The original address registers occupy a localized patch of polylogarithmic diameter. Connector strips carry coherent copies to each coordinate decoder. A second XOR fanout clears the copies. Each decoder's output boundary faces the corresponding axis endpoints.

\subsection{Exactness of a dynamic implementation}

Let \(K_m\) be the Kraus operator for measurement record \(m\) before the corresponding correction \(C_m\).

\begin{definition}[Exact implementation in each measurement branch]
\label[definition]{def:branchwise}
A dynamic circuit implements a unitary \(U\) exactly on its logical input subspace when
\begin{equation}
  C_mK_m=\gamma_m U
  \label{eq:branchwise-unitary}
\end{equation}
for every possible record \(m\), where \(\gamma_m\) is independent of the logical input and \(\sum_m|\gamma_m|^2=1\).  All unmeasured work registers are returned to their specified clean states, and measured work is reset.
\end{definition}

For an input density operator $\omega$, \cref{eq:branchwise-unitary} implies
\begin{equation}
  \sum_m C_mK_m\omega K_m^\dagger C_m^\dagger=U\omega U^\dagger.\label{eq:branchwise-channel}
\end{equation}
The probability \(|\gamma_m|^2\) is independent of the logical input,
so the measurement record reveals no address information. Exact
teleportation, corrected cluster-state Clifford circuits, and the
fanout circuit below satisfy this condition. In a sequence of exact
stages, the corrected branch operators multiply, and their scalar
factors remain input-independent. A second XOR call clears a computed
flag if the intervening operation preserves its predicate controls and
uses the flag only as a control.
Supplemental Sec.~S4.7 gives the composition and cleanup arguments.

\subsection{Resource measures}

In asymptotic resource bounds, \(\log x\) denotes
\(\log_2\max\{2,x\}\). We use the following resource measures.
\begin{description}[leftmargin=1em,style=nextline]
  \item[Circuit depth \(\Dfull\)]
  The number of sequential quantum layers, including local gates, measurements, feedforward-selected quantum corrections, and resets. This count includes resource-state preparation and cleanup and excludes classical processing and communication latency.

  \item[Total \(T\)-gate count \(\Tcount\)]
  The number of \(T\) or \(T^\dagger\) gates in a Clifford+\(T\) circuit. We state the costs of approximate synthesis separately.

  \item[Sequential \(T\)-layer count \(\Tdepth\)]
  The number of sequential \(T/T^\dagger\) layers after the chosen exact decomposition.

  \item[Reserved ancillary lattice sites \(\Qanci\)]
  The number of distinct ancillary hardware sites reserved across all
  stages of the construction, excluding data and input-address sites.
  A site reused in multiple stages is counted once. The count includes
  sites reserved for Bell pairs, cluster states, routing, flags, and other
  workspace.
\end{description}

\begin{remark}[Balanced boxes]
\label[remark]{rem:balanced}
A family is \emph{balanced} when all side lengths are within constant factors of a common \(L\).  Then \(N=\Theta(L^d)\).  For fixed \(d\ge2\),
\begin{gather}
  \sum_{\mu=1}^{d}L_\mu^2=O(N),\label{eq:balanced-area}\\
  \sum_{\mu=1}^{d}L_\mu\log L_\mu=O(N).\label{eq:balanced-count}
\end{gather}
These inequalities give \(O(N)\) \(T\)-count and reserved ancillary sites on balanced boxes.
\end{remark}

\subsection{Depth and space bounds}
\begin{theorem}[Two-dimensional compact-address Pauli SELECT oracle]
\label[theorem]{thm:2d-select}
Let \(\{P_{u,v,\tau}\}\) be a \((2,s,q,\rho,\chi)\)-spatially indexed family on an \(L_x\times L_y\) rectangle, with \(N=sL_xL_y\) address slots, and put \(L_{\max}=\max\{L_x,L_y\}\).  The oracle \(\SELECT_P\) has an exact two-dimensional nearest-neighbor dynamic implementation with
\begin{align}
  \Dfull^{\mathrm{rot}}&=O(1),\label{eq:2d-native}\\
  \Qanci^{\mathrm{rot}}&=O\!\left(N+L_x^2+L_y^2\right),\label{eq:2d-native-sites}\\
  \Dfull^{\mathrm{CT}}&=O\!\left(\log\log L_{\max}\right),\label{eq:2d-ct-depth}\\
  \Tdepth^{\mathrm{CT}}&=O(1),\label{eq:2d-ct-t-depth}\\
  \Tcount^{\mathrm{CT}}&=O\!\bigl(N+L_x\log L_x\notag\\
  &\quad+L_y\log L_y\bigr),\label{eq:2d-ct-count-sites}\\
  \Qanci^{\mathrm{CT}}&=O\!\left(N+L_x^2+L_y^2\right).\label{eq:2d-ct-sites}
\end{align}
The superscript $\mathrm{rot}$ refers to the model with arbitrary exact single-qubit rotations, and $\mathrm{CT}$ to exact Clifford+$T$. The hidden constants may depend on $s,q,\rho,\chi$. If \(L_x,L_y=\Theta(\sqrt N)\), both implementations reserve \(O(N)\) ancillary sites. The first has constant circuit depth. The Clifford+\(T\) implementation has depth \(O(\log\log N)\), constant \(T\)-depth, and \(O(N)\) \(T\)-count.
\end{theorem}

The axis decoders run in parallel within each pass. The forward pass
sets the flags, and the cleanup pass clears them. At fixed dimension
and with fixed numbers of term types and overlap color classes, flag
distribution, controlled Pauli operations, and cleanup of the local
and distributed flags together add constant depth.
For $k_\mu=\lceil\log_2 L_\mu\rceil$ bits, the adaptive measurements
and Clifford corrections in the equality circuit give
$O(\log k_\mu)$ depth. Its Toffoli decompositions use parallel
$T$ gates. With arbitrary exact single-qubit gates, equality takes
constant depth. \Cref{sec:resource-proof} accounts for all stages.

%% file: sections/03_construction.tex
\section{Coordinate-factorized construction}
\label{sec:construction}

We build one decoder per coordinate, with equality flags at ordered
boundary ports. The SELECT circuit distributes these flags across
the grid, combines them in each cell, and clears them after the
controlled operation. We first describe the primitives used by the
decoders.

\subsection{Exact dynamic interfaces}
\label{sec:primitives}

Each primitive uses fixed input and output ports. A predicate is
a Boolean address condition, a flag is the qubit holding its value,
and a port is a designated hardware site for a register.

\paragraph{Path fanout}
Unbounded fanout is a primitive in related constant-depth Boolean
circuit models
\cite{HoyerSpalek2005Fanout,TakahashiTani2016Collapse,Allcock2024ConstantDepth}.
The following interface implements fanout along a nearest-neighbor path.

\begin{lemma}[Exact local dynamic fanout]
\label[lemma]{lem:fanout}
Let a source qubit \(c\) and \(m\) target qubits \(b_1,\ldots,b_m\) occur in this order along a nearest-neighbor path, with enough resettable mediator sites between designated ports.  There is an exact dynamic Clifford circuit for
\begin{equation}
  \ket{x}_c\ket{y_1,\ldots,y_m}_b
  \longmapsto
  \ket{x}_c\ket{y_1\oplus x,\ldots,y_m\oplus x}_b
  \label{eq:path-fanout}
\end{equation}
with \(\Dfull=O(1)\), \(\Tcount=\Tdepth=0\), and \(O(\ell)\) ancillary sites, where \(\ell\) is the path length.  The same statement holds for several vertex-disjoint paths in parallel.
\end{lemma}

We use the measurement-based fanout of B\"aumer and Woerner
\cite{BaumerWoerner2025LongRange}.
The bounds include state preparation, corrections, and reset.
A second call clears copies produced by the first, provided their
control values have been preserved.

\paragraph{Local Clifford computation}

The multi-controlled Toffoli circuit uses Clifford corrections
chosen from the measurement outcomes. The following lemma gives their
cost on the lattice.

\begin{lemma}[Two-dimensional dynamic Clifford compiler]
\label[lemma]{lem:clifford-mbqc}
Let \(C\) be a classically specified Clifford unitary on \(n\) logical qubits.  Given designated input and output ports on the boundary of an \(O(n)\times O(n)\) two-dimensional patch, \(C\) has an exact nearest-neighbor dynamic implementation with
\begin{align}
 &\Dfull=O(1),\label{eq:clifford-mbqc-depth}\\
 &\Tcount=\Tdepth=0,\label{eq:clifford-mbqc-t-resources}\\
 &\Qanci=O(n^2).\label{eq:clifford-mbqc-resources}
\end{align}
The Clifford description and its Pauli measurement pattern may be selected from an earlier classical measurement record.  No stabilizer state is supplied as an input resource.
\end{lemma}

\begin{proof}
A linear nearest-neighbor synthesis of $C$ has depth $O(n)$ on $n$
wires \cite{MaslovYang2023Clifford}. In the cluster-state translation,
one direction of the lattice indexes the wires and the other advances
through the gate layers, so the pattern uses an $n\times O(n)$
rectangle \cite{RaussendorfBrowneBriegel2003MBQC}. The bounded-degree
cluster is prepared with a constant number of local CZ layers.
Clifford gates propagate Pauli byproducts to Paulis. The required
measurement axes are Pauli axes and preceding outcomes can change
only the signs of these measurements. The classical controller
absorbs the sign changes and computes the output corrections, so
the Pauli measurements can run in a single round. A known port
permutation can be included in the Clifford, with boundary lanes
as in Supplemental Sec.~S4. The controller chooses the pattern from
the earlier record before starting the measurements. The output
Pauli correction and reset complete the circuit in a constant number
of layers.
\end{proof}

\paragraph{Equality oracle with arbitrary single-qubit gates}

\begin{lemma}[Constant-depth equality oracle]
\label[lemma]{lem:native-equality}
With arbitrary single-qubit gates, each word \(u\in\{0,1\}^k\) has an exact equality circuit with fixed boundary ports for the \(k\)-qubit input \(z\) and the target \(b\). It implements
\begin{equation}
  \ket{z}\ket{b}
  \longmapsto
  \ket{z}\ket{b\oplus[z=u]}
  \label{eq:native-equality-map}
\end{equation}
with \(\Dfull=O(1)\) and
\begin{equation}
  \Qanci=O\!\left(k^2\log^2 k\right).
  \label{eq:native-equality-resources}
\end{equation}
All work qubits are returned to \(\ket{0}\).
\end{lemma}

The construction uses the exact multi-input AND of Zi \emph{et al.} \cite[Lemma~4.11]{Zi2026HammingWeight}, with $X$ conjugations for negative
controls. Compute the predicate into a clean temporary qubit, XOR it
into the arbitrary target, and clear the temporary qubit with a fresh
implementation of the logical inverse. Supplemental Sec.~S4.1 accounts for
the fixed ports and workspace. For $k=0$, flip the target. For $k=1$, use a CNOT with control polarity set by $u$.

Zi et al.\ provide the exact AND for arbitrary single-qubit
gates. The Clifford+\(T\) branch uses the logical decomposition
of Tserkis et al.\ We supply the nearest-neighbor fixed-port
implementations and resource counts.

\paragraph{Multi-controlled Toffoli gates}

The multi-controlled Toffoli (MCT) gate \(\MCT_{k+1}\) has \(k\) control
qubits and one target qubit. Its action is
\begin{equation}
  \ket{c_1,\ldots,c_k,t}
  \longmapsto
  \ket{c_1,\ldots,c_k,t\oplus c_1c_2\cdots c_k}.
  \label{eq:mct-map}
\end{equation}
For \(k\ge2\), the teleportation circuit of Tserkis \emph{et al.}
uses \(k-1\) Toffoli gates on disjoint triples and \(k-2\) Bell pairs
(\(2k-4\) qubits) \cite{Tserkis2026MCT}.
The Toffolis run in one layer. Measurements and classically
controlled Clifford gates are scheduled by level of the tree.

\begin{lemma}[Clifford+\texorpdfstring{\(T\)}{T} implementation of the MCT gate]
\label[lemma]{lem:local-mct}
For every \(k\ge1\), \(\MCT_{k+1}\) has an exact two-dimensional nearest-neighbor dynamic Clifford+\(T\) implementation between fixed logical ports with
\begin{align}
  \Dfull&=O(\log k),\label{eq:local-mct-depth}\\
  \Tcount&\le 7(k-1)\quad(k\ge2),
  \label{eq:local-mct-time}\\
  \Tdepth&\le1,\\
  \Qanci&=O(k^2).
  \label{eq:local-mct-space}
\end{align}
For \(k=1\) the gate is a Clifford CNOT.  All resource states are prepared from \(\ket{0}\) inside the counted patch.
\end{lemma}

\begin{proof}
We use the logical MCT decomposition of Tserkis \emph{et al.}
\cite[Sec.~III]{Tserkis2026MCT}. To implement it between fixed ports,
we place its $O(k)$ live wires on the boundary of an
$O(k)\times O(k)$ patch. The compiler of \cref{lem:clifford-mbqc}
prepares the Bell pairs and implements the Clifford layers of
Selinger's seven-$T$ decomposition \cite{Selinger2013TDepth}.
The Toffoli triples are disjoint, so their $T$ gates share one layer.

We schedule the $Z$-basis teleportation measurements from leaves to
root and the $X$-basis cleanup from root to leaves. The same patch
implements each level's Clifford corrections in constant depth with
the compiler. Measured sites are reset after the required corrections.
The two passes each have $O(\log k)$ levels. Supplemental Sec.~S4.1
gives the paths between the holding sites and the fixed ports.
\end{proof}

The parallel Toffoli layer contributes all $T$ gates. The adaptive
measurements and Clifford corrections determine the size-dependent
part of the circuit depth.

\subsection{Binary-to-one-hot decoding}
\label{sec:onehot}

\begin{figure*}[t]
\centering\includegraphics[width=\linewidth]{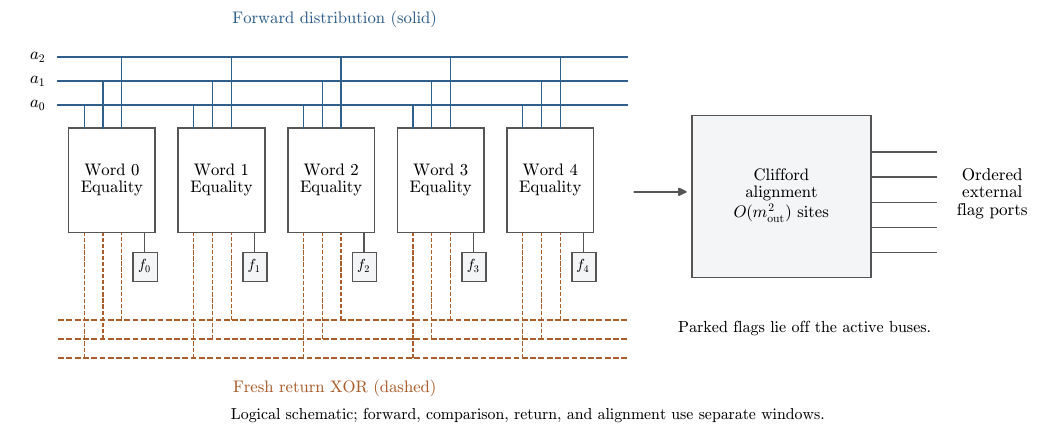}
\caption{Logical modules of the aligned coordinate XOR decoder. Separate
tracks distribute each compact address bit to all word-equality tiles,
which run in parallel. Fresh fanout calls clear the copies at their return
ports. A counted Clifford alignment region provides ordered boundary
flags using the conservative $O(m_{\rm out}^2)$ footprint. Dashed return tracks and parked target flags are shown separately from
the forward distribution. Initial and final alignment transport arbitrary
external flags. Arrows indicate logical flow in separate stages;
the schematic leaves finite layout constants and congestion unspecified.}
\label{fig:onehot-decoder}
\end{figure*}

For \(m_{\rm out}\ge1\), define
\begin{equation}
  [\onehot_{m_{\rm out}}(z)]_u=[z=u],\qquad 0\le u<m_{\rm out}.
  \label{eq:onehot-definition}
\end{equation}
In particular, \(\onehot_{m_{\rm out}}(z)=0^{m_{\rm out}}\) for every unused binary label \(z\ge m_{\rm out}\).

\begin{lemma}[Binary-to-one-hot decoder with ordered output ports]
\label[lemma]{lem:onehot}
Let \(k=\lceil\log_2m_{\rm out}\rceil\).  A localized \(k\)-qubit register \(a\) and \(m_{\rm out}\) flag ports \(f_0,\ldots,f_{m_{\rm out}-1}\) admit the exact two-dimensional nearest-neighbor dynamic map
\begin{equation}
  D_{m_{\rm out}}:\quad
  \ket{z}_a\ket{f}_F
  \longmapsto
  \ket{z}_a\ket{f\oplus\onehot_{m_{\rm out}}(z)}_F
  \label{eq:onehot-map}
\end{equation}
with the flag ports arranged in order along a chosen boundary.  With arbitrary single-qubit gates, the decoder has
\begin{align}
  \Dfull&=O(1),\label{eq:onehot-native-depth}\\
  \Qanci&=O(m_{\rm out}^2).\label{eq:onehot-native-resources}
\end{align}
The exact Clifford+\(T\) implementation obeys
\begin{align}
  \Dfull&=O(\log\log m_{\rm out}),\label{eq:onehot-ct-depth}\\
  \Tcount&\le 7m_{\rm out}(k-1),
  \label{eq:onehot-ct-time}\\
  \Tdepth&\le1,\\
  \Qanci&=O(m_{\rm out}^2).
  \label{eq:onehot-ct-space}
\end{align}
The decoder is a logical XOR oracle and hence \(D_{m_{\rm out}}^2=I\).  All address-copy, cluster, routing, and alignment work is clean at the output.
\end{lemma}

\begin{proof}
For $m_{\rm out}=1$, toggle the sole flag with $X$. For $m_{\rm out}\ge2$, use one
fixed-port equality tile for each $0\le u<m_{\rm out}$.
Supplemental Secs.~S4.1--S4.3 specify and count the
interleaved forward and return paths, compact source, flag lanes, and
alignment regions. Initial alignment transports an arbitrary external
flag register, including nonzero flags. Forward fanout supplies
coherent address copies to the disjoint tiles, which implement
\begin{equation}
 f_u\longmapsto f_u\oplus\bigwedge_{i=1}^k[a_i=u_i].
 \label{eq:word-equality}
\end{equation}
The equality tiles for the gate set with arbitrary single-qubit gates reserve a total of \(Q_{\rm module}^{\rm rot}\) sites, with
\begin{equation}
 Q_{\rm module}^{\rm rot}=O\!\left(m_{\rm out}k^2\log^2 k\right).
 \label{eq:native-word-tile-sites}
\end{equation}
The Clifford+$T$ tiles reserve $O(m_{\rm out}k^2)$ sites and use at most
$7m_{\rm out}(k-1)$ $T$ gates in one $T$ layer. Return fanout clears the
address copies, and final alignment restores the ordered flag ports.
The interfaces in Supplemental Secs.~S4.1--S4.3 take constant depth, and the
complete decoder reserves $O(m_{\rm out}^2)$ sites. The parallel comparisons
compute the indicator in \cref{eq:onehot-definition}. Every corrected
measurement branch implements this XOR map, preserving coherence
across addresses.
\end{proof}

\begin{remark}[Decoder area on balanced lattices]
\label[remark]{rem:decoder-sidecar}
For the specified layout, a single decoder for all \(N\) words
has an \(O(N^2)\) site-cover bound. Decoding each coordinate separately
uses decoders of width \(m_{\rm out}=L_\mu\) and gives a combined cover
of \(O(\sum_\mu L_\mu^2)\). This bound is \(O(N)\) on balanced lattices
at fixed \(d\ge2\).
\end{remark}

\subsection{Two-dimensional SELECT circuit}
\label{sec:two-dimensional}

On an \(L_x\times L_y\) rectangle, the first coordinate \(u\) is the row index and the second coordinate \(v\) is the column index.  Write the compact basis address as \(\ket{x,y,t}\), where \(x\) and \(y\) are the values in the coordinate registers \(a^{(x)}\) and \(a^{(y)}\), and \(t\) is the input type code.

\paragraph{Step 1: decode the coordinates and type}
Invoke \(D_{L_x}\) and \(D_{L_y}\) from \cref{lem:onehot} in parallel to create
\begin{align}
  r_u&=[x=u],\quad 0\le u<L_x,\label{eq:row-column-flags}\\
  c_v&=[y=v],\quad 0\le v<L_y.\label{eq:column-flags}
\end{align}
The decoder regions return the row and column flags at ordered ports along two adjacent boundaries.  A constant-size exact decoder creates type flags \(q_\tau=[t=\tau]\).  An out-of-range coordinate sets no flag on its axis. An unused type label sets no type flag.

\paragraph{Step 2: distribute row, column, and type flags}
For each \(u\), choose a horizontal path visiting one stored row-copy port in every cell \((u,v)\).  Paths for different rows are disjoint, so all row fanouts run together.  Similarly, all column fanouts run together in a second dynamic round.  A constant number of type flags are distributed along reserved Hamiltonian paths through the cell supertiles; they may be time-multiplexed in \(O(s)=O(1)\) rounds.  At the end of this stage, cell \((u,v)\) contains stored values
\begin{align}
  r_{u,v}&=r_u,\label{eq:distributed-copies}\\
  c_{u,v}&=c_v,\label{eq:distributed-column-copies}\\
  q_{u,v,\tau}&=q_\tau.\label{eq:distributed-type-copies}
\end{align}

Horizontal and vertical mediator tracks can cross inside a supertile.
They run in separate rounds, with the outputs stored on distinct qubits
off the active tracks. Each crossing therefore uses a resettable
mediator site.
The logical routing pattern is shown in \cref{fig:overall}; the coordinate decoders supplying its boundary ports are the modules in \cref{fig:onehot-decoder}.

\paragraph{Step 3: form local term flags}
At every slot, compute
\begin{equation}
  h_{u,v,\tau}
  =r_{u,v}\wedge c_{u,v}\wedge q_{u,v,\tau}
  \label{eq:local-term-flag}
\end{equation}
into a fresh qubit.  The conjunction has constant arity and can be implemented by \(O(1)\) Toffolis with \(O(1)\) clean local work.  For one fixed type \(\tau\), all cells compute in parallel; the \(s\) types use \(O(s)=O(1)\) subrounds because term flags at the same cell share their row and column controls.  Cleanup uses the same subround schedule.

\paragraph{Step 4: apply the selected Pauli}
For a signed Pauli
\(
  P_{u,v,\tau}=\sigma_{u,v,\tau}\bigotimes_j p_j
\)
with \(\sigma_{u,v,\tau}\in\{+1,-1\}\), fan the term flag to at most \(q\) nearby control copies.  Apply controlled \(p_j\) to each data qubit.  Controlled single-qubit Paulis are Clifford; a negative sign is implemented by \(Z\) on the term flag.  Execute the \(\chi\) overlap-color classes sequentially.  Compiled supports are disjoint within each class. After the
controlled Pauli gates in a class, repeat the fanout to clear their
local control copies while their term flags are still available.

\paragraph{Step 5: uncompute the flags and address copies}
Apply the local XOR circuits again to uncompute the term flags. Repeat the fanout of \cref{lem:fanout} to uncompute the type, column, and row copies, then apply the coordinate and type XOR decoders again. Each call implements the logical inverse with its own measurements and corrections. Reset measured work qubits before reusing their sites.

\paragraph{Correctness}

For a valid basis address \(\ket{x,y,t}\), only \(r_x\), \(c_y\), and \(q_t\) are set. Therefore \cref{eq:local-term-flag} sets exactly \(h_{x,y,t}\) to one, and the colored controlled-Pauli schedule applies \(P_{x,y,t}\) to the data.  For an invalid address, at least one flag family is all zero, so the data action is identity.  Cleanup changes controls and work but does not reapply the selected Pauli.  Hence the logical basis-state map is exactly \cref{eq:spatial-select}.

Each decoder, fanout, and local Boolean circuit implements its XOR
oracle in every corrected measurement branch, as in
\cref{def:branchwise}. The composition therefore gives the same
logical map for superpositions of addresses and for addresses entangled
with the data.

\subsection{Depth and ancillary-site bounds}
\label{sec:resource-proof}

\begin{proof}[Proof of \cref{thm:2d-select}]
The row and column decoders run in parallel within each pass. With arbitrary single-qubit
gates, their circuit depth is constant. Write the Clifford+$T$ depth and $T$-count
of the coordinate decoding and cleanup as $D_{\rm coord}^{\rm CT}$
and $T_{\rm coord}$, respectively. Then
\begin{align}
  D_{\rm coord}^{\rm CT}&=O\!\left(\log\log L_{\max}\right),\label{eq:coordinate-depth}\\
  T_{\rm coord}&=O\!\left(L_x\log L_x+L_y\log L_y\right).\label{eq:coordinate-t-count}
\end{align}
Both implementations reserve $O(L_x^2+L_y^2)$ sites for the aligned
coordinate decoders. The Clifford+$T$ decoder has constant $T$-depth,
and the type decoder is constant size in either model.

Each data cell is a constant-size supertile with separate stored ports
for the three flag families, local term flags, and short control tracks.
Horizontal and vertical distribution run in separate rounds and
reuse crossing sites.
\Cref{lem:fanout} makes each distribution a constant-depth Clifford
stage. The local conjunctions use $O(N)$ Toffolis in a constant number
of parallel layers. The controlled signed Paulis are Clifford and
occupy $\chi=O(1)$ color rounds. Let $D_{\rm dec}^{\rm CT}(L_\mu)$
denote the depth of one complete coordinate decoder call. Type decoding,
connectors, distribution, local control, and cleanup outside the
coordinate decoder calls add constant depth. The forward and cleanup
passes run in sequence and contribute at most twice the larger decoder
depth. Thus
\[
  \Dfull^{\rm CT}
  \le 2\max_{\mu\in\{x,y\}} D_{\rm dec}^{\rm CT}(L_\mu)+O(1).
\]

The two decoder regions reserve $O(L_x^2+L_y^2)$ sites.
Data supertiles and distribution tracks reserve $O(N)$ sites. With
$k_\mu=\lceil\log_2L_\mu\rceil$, the common-address strips use
$O(k_xL_x+k_yL_y)$ sites, and corner and axis adapters fit within
$O(L_x^2+L_y^2+N)$ sites. Active paths avoid stored logical registers.
Stages share workspace only after reset.
The reserved union therefore has size \(O(N+L_x^2+L_y^2)\).
For the Clifford+\(T\) implementation, summing the \(T\) counts
and taking maxima of parallel decoder depths gives the bounds in
\cref{thm:2d-select}.
\end{proof}

\begin{table*}[t]
\centering
\caption{Resource bounds by stage for \cref{thm:2d-select}, including
uncomputation. The fixed term-type register has constant decoding cost.
The total is for a balanced box with $L_x,L_y=\Theta(\sqrt N)$.}
\label{tab:2d-resources}
\normalsize
\begin{tabularx}{\textwidth}{@{}P{.21\textwidth}P{.15\textwidth}P{.17\textwidth}P{.17\textwidth}P{.09\textwidth}Y@{}}
\toprule
& \multicolumn{2}{c}{Circuit depth} & \multicolumn{2}{c}{Clifford+\(T\) resources} & \\
\cmidrule(lr){2-3}\cmidrule(lr){4-5}
Stage & Arbitrary exact single-qubit gates & Exact Clifford+\(T\) & \(T\)-count & \(T\)-depth & Reserved ancillary sites \\
\midrule
Coordinate and type decoding and alignment
  & \(O(1)\) & \(O(\log\log L_{\max})\)
  & \(O(L_x\log L_x+L_y\log L_y)\) & \(O(1)\) & \(O(L_x^2+L_y^2)\) \\
\specialrule{.25pt}{.6pt}{.6pt}
Row, column, and type distribution
  & \(O(1)\) & \(O(1)\) & \(0\) & \(0\) & \(O(N)\) \\
\specialrule{.25pt}{.6pt}{.6pt}
Local conjunctions
  & \(O(1)\) & \(O(1)\) & \(O(N)\) & \(O(1)\) & \(O(N)\) \\
\specialrule{.25pt}{.6pt}{.6pt}
Controlled signed Paulis
  & \(O(1)\) & \(O(1)\) & \(0\) & \(0\) & \(O(N)\) \\
\midrule
Total for a balanced box
  & \(O(1)\) & \(O(\log\log N)\) & \(O(N)\) & \(O(1)\) & \(O(N)\) \\
\bottomrule
\end{tabularx}
\end{table*}

The stage-by-stage accounting in \cref{tab:2d-resources} separates the
gate-model-dependent decoder depth from the constant-depth spatial routing.

\begin{remark}[Comparison with full-address replication]
\label[remark]{rem:full-address-replication}
Copying all \(\Theta(\log N)\) address bits to every slot uses
\(\Theta(N\log N)\) stored controls before any equality comparisons.
Our circuit stores one row flag and one column flag per cell, for
\(2L_xL_y=O(N)\) coordinate copies. The two coordinate decoders
perform the comparisons.
\end{remark}

\subsection{Single-site SELECT circuits under a common circuit model}
\label{sec:contribution-interface}

The single-site task from the introduction makes the effect of sharing
predicates explicit. On a square lattice of side $L=2^k$, cell-local
full-word comparison evaluates $N$ predicates on $2k$ bits and uses
$2kN$ sites to store the full address copies. The coordinate circuit
evaluates $2L$ predicates on $k$ bits and uses one two-input conjunction
per site.
The comparisons in \cref{tab:same-task-comparison} additionally count
the routing and cleanup of their specified fixed-placement schedules.

For a lattice \(\Lambda\) with binary address space \(\mathcal A\),
the single-site lookup acts as
\begin{equation}
  \SELECT_X
  =\sum_{v\in\Lambda}\proj{v}\otimes X_v
   +\sum_{z\in\mathcal A\setminus\Lambda}\proj{z}\otimes I.
  \label{eq:select-x}
\end{equation}
We compare three implementations of \cref{eq:select-x} with
$L=2^k\ge2$ and $N=L^2$. In each case, the $a=2k$-qubit address starts
in the same localized boundary patch. All three implementations use
the same data-qubit positions in a constant-density expansion of the
square grid, with ancillary lanes and short endpoint spurs in each
constant-size supertile. They also use the same exact dynamic
Clifford+$T$ model and depth convention of \cref{sec:setting},
product-state ancillary inputs, equality circuits with seven \(T\)
gates per Toffoli, and exact uncomputation. The entries bound the specified schedules. Supplemental Sec.~S5 compares complete Heisenberg schedules that share an ancillary-site budget. Resource states are prepared within
each circuit.

\begin{table*}[t]
\centering
\caption{The same $\SELECT_X$ task and input placement. Entries are
upper bounds for the specified implementations, with no claim of optimality.
Here $N=L^2$, $k=\log_2L$, and $a=2k=\log_2N$.}
\label{tab:same-task-comparison}
\normalsize
\renewcommand{\arraystretch}{1.5}
\begin{tabularx}{\textwidth}{@{}P{.23\textwidth}P{.24\textwidth}P{.22\textwidth}Y@{}}
\toprule
Implementation & $T$-count including cleanup & Circuit depth & Reserved ancillary sites\\
\midrule
\multirow[t]{2}{.23\textwidth}{Full-word decoder \cite{LowKliuchnikovSchaeffer2024Lookup} with columnwise delivery}
& $14N(a-1)$ & $O(L+\log a)$ & $O(N^2+NL)$\\
& $=O(N\log N)$ & $=O(\sqrt N)$ & $=O(N^2)$\\[3pt]
\multirow[t]{2}{.23\textwidth}{Serial word equality \cite{Babbush2018ElectronicSpectra} with a remote-CNOT rail \cite{BaumerWoerner2025LongRange}}
& $14N(a-1)$ & $O(N\log a)$ & $O(N+a^2)$\\
& $=O(N\log N)$ & $=O(N\log\log N)$ & $=O(N)$\\[3pt]
\multirow[t]{2}{.23\textwidth}{Separate coordinate decoding and one local AND}
& $14N+28L(k-1)$ & $O(\log k)$ & $O(N+2L^2)$\\
& $=O(N)$ & $=O(\log\log N)$ & $=O(N)$\\
\bottomrule
\end{tabularx}
\end{table*}

The external full-word decoder in the first row computes all $N$
flags in parallel.
Within each column, the $L$ remote CNOTs from flags to data qubits use disjoint routes, with reset
between columns. The decoder runs again to clear the flags. The $O(\sqrt N)$ depth in
this row applies to this external decoder and columnwise delivery
schedule. The cut argument in Supplemental Sec.~S5.5 concerns
that interface. Supplemental Sec.~S7 separately
compiles cell-local full-word comparison, which distributes raw
address bits and compares them at the data cells.
The second row reuses one equality tile and one $O(N)$-site remote-CNOT
rail. For each $v$, compute $[z=v]$, apply the remote CNOT, and clear the
flag. A short endpoint spur keeps data off the mediator path. The third
row uses two calls per coordinate decoder and two Toffolis per cell to
compute and clear $r_uc_v$.
Other SELECT circuits exploit structure in the encoding or Hamiltonian. Expanded encodings can supply controls directly \cite{SteudtnerWehner2020NoToffoli}. In a lattice gauge theory construction, Rhodes \emph{et al.} separate the site and term type and traverse sites by unary iteration \cite{RhodesKreshchukPathak2024LGT}. Boyd partitions Pauli terms into linearly independent commuting sets, with the depth reduction depending on their average size \cite{Boyd2023ParallelLCU}.

Unary iteration is another approach with linear \(T\)-count
\cite{Babbush2018ElectronicSpectra}. Supplemental Sec.~S5 compares the
published threaded construction on the seven-type Heisenberg oracle.
Supplemental Sec.~S3 gives the conditions for depth comparisons
with other circuits, including Wan's fixed-arity fermionic SELECT
circuit \cite{Wan2021SelectH}.

\subsection{Fixed dimension and local-unitary extensions}
\label{sec:dimensions}
\begin{corollary}[Spatial Pauli SELECT oracle in fixed dimension]
\label[corollary]{thm:d-select}
For fixed $d\ge2$ and fixed $s,q,\rho,\chi$, the construction on
$\Lambda$ has
\begin{align}
 \Dfull^{\rm CT}&=O(\log\log L_{\max}),\\
  \Tdepth^{\rm CT}&=O(1),\label{eq:d-ct-depth}\\
 \Tcount^{\rm CT}&=O\!\left(N+\sum_\mu L_\mu\log L_\mu\right),\\
  \Qanci^{\rm CT}&=O\!\left(N+\sum_\mu L_\mu^2\right),\label{eq:d-ct-count-sites}\\
 \Dfull^{\rm rot}&=O(1),\\
  \Qanci^{\rm rot}&=O\!\left(N+\sum_\mu L_\mu^2\right).
 \label{eq:d-native}
\end{align}
On balanced boxes the ancillary-site and $T$-count bounds are $O(N)$.
\end{corollary}
\begin{proof}
For each axis $\mu$, the flag $[a^{(\mu)}=u]$ follows a Hamiltonian
path in the slice $H_{\mu,u}=\{\bm x\in\Lambda:x_\mu=u\}$.
The slices of a fixed direction are disjoint, so they run in parallel.
The $d$ directions run in separate rounds. At fixed $d$, the copies
and local conjunctions use $O(N)$ sites and constant circuit depth.
The coordinate decoders run in parallel on planar regions embedded
in the $d$-dimensional hardware grid.
Their costs give the sums in the statement, with the simplification
on balanced boxes following from \cref{rem:balanced}.
\end{proof}

\label{sec:local-unitaries}
\begin{corollary}[Approximation error of a local-unitary SELECT oracle]
\label[corollary]{cor:local-unitary-short}
Suppose the block for label $j$ applies $\widehat U_j$ when its flag
is set and acts as the identity otherwise. Each block preserves its
flag, restores its work qubits to \(\ket{0}\), and has bounded local
support. Assume a bounded overlap coloring and
$\|\widehat U_j-U_j\|\le\delta_U$ for each valid label. Replacing
the controlled Paulis by these blocks gives
\begin{equation}
  \|\widetilde{\SELECT}_U-\SELECT_U\|
 =\max_{j\in\mathcal J_P}\|\widehat U_j-U_j\|
 \le\delta_U.\label{eq:local-u-short-error}
\end{equation}
Unused labels carry the identity. Compiling each local block to a
given tolerance keeps the error of one oracle call within that
tolerance for coherent address inputs, uniformly in $N$.
\end{corollary}
\begin{proof}
In the computational address basis the difference is block diagonal.
For a normalized address--data state, the squared norm of its image
is the sum of the squared norms in the orthogonal address blocks.
This is at most the largest squared block norm, which is attained
on a state supported on a maximizing block.
\end{proof}

%% file: sections/06_discussion.tex
\section{Discussion}
\label{sec:discussion}

For bounded-range, spatially indexed Pauli families on balanced lattices
of fixed dimension, coordinate factorization gives an exact nearest-neighbor
dynamic Clifford+$T$ SELECT circuit with $O(\log\log N)$ depth and $O(N)$
reserved ancillary sites. Cells in the same row or column reuse a
coordinate flag, reducing the number of equality tests and the amount
of control information to clear. Supplemental Secs.~S5--S8 give the
compiled examples for single-site selection and the square-lattice
Heisenberg model.

For rectangles with growing aspect ratio, the
$O(N+L_x^2+L_y^2)$ cover can be superlinear. The depth bound assumes the
dynamic controller model of \cref{sec:dynamic-model}. In compiled
circuits, the locations of the flag registers and workspace affect
routing and reset costs. Classical feedforward affects completion time,
and the parallel $T$ layers require a supply of magic states.

Future work can test whether the same-grid depth gains persist on larger
lattices and for a broader range of local Hamiltonians. A compiler that
jointly places flag storage and parity work could reduce round-trip
routing while accounting for reset and classical feedforward. Comparing
the quantum-layer count with completion times at measured controller
latencies would help assess the cost of repeated SELECT oracle calls.

\label{sec:body-end}

%% file: supplement/sections/patches.tex
\section{Dyadic patches for reducing persistent storage}
\label{sec:patches}
\label{app:iterator}

On a balanced two-dimensional grid, the high address bits select
an aligned dyadic patch and a sequential iterator uses the low bits.
The construction reserves $O(N)$ ancillary sites.

The persistent storage $\Wpers$ counts the maximum number of work
qubits carrying a logical state after coarse-flag cleanup, each low-bit
broadcast and rail reset, initialization, each prefix update, every
single-step Manhattan move, each operator-color subround, final prefix
erasure, and final cleanup. Temporary work within each primitive counts
toward $\Qanci$, so $\Wpers\le\Qanci$.

\subsection{Dyadic padding and literal address split}

For a binary address $(x,y,t)$, pad both coordinate ranges and the
type range to powers of two:
\begin{equation}
 \bar L_\mu=2^{\lceil\log_2 L_\mu\rceil}\quad(\mu=x,y),
 \qquad \bar s=2^{\lceil\log_2 s\rceil}.
 \label{eq:dyadic-padding}
\end{equation}
Added labels select the identity and $\bar N=\bar L_x\bar L_y\bar s=\Theta(N)$.
For $1\le B\le N$, choose patch sides $\ell_\mu=2^{e_\mu}$ so that
$K=\bar s\ell_x\ell_y=\Theta(B)$ and $G=\bar N/K=\Theta(N/B)$.
Alternate between axes when increasing $e_\mu$, subject to
$0\le e_\mu\le\log_2\bar L_\mu$. Both the patch and coarse grid then
have bounded aspect ratios. Rounding to a feasible endpoint affects
only constants because the type count is fixed.

The patch index is $(x_{\mathrm{high}},y_{\mathrm{high}})$.
The local word $r=(y_{\mathrm{low}},x_{\mathrm{low}},\tau)$ has
$b=\log_2K=O(\log B)$ bits, with the type bits least significant.

\subsection{Construction}

\paragraph{Coarse patch flag.}
Apply the coordinate-factorized construction on the balanced coarse patch grid to XOR one selector \(g_p\) into every patch port.  Immediately uncompute all coarse row/column flags and their decoder workspace, leaving only the \(G\) patch flags.  Algebraically, if \(D\) creates and distributes the coordinate flags and \(C\) computes their local conjunctions, then
\begin{equation}
  D^{-1}CD:\quad
  \sum_p\alpha_p\ket{p}\ket{0}_w\ket{0}_g
  \longmapsto
  \sum_p\alpha_p\ket{p}\ket{0}_w\ket{e_p}_g.
  \label{eq:clean-patch-flags}
\end{equation}
Here $w$ is the coarse decoder and distribution work, and
$e_p$ has a single one at patch $p$. The XOR decoder and fanout
primitives implement $D^{-1}$ in a fresh invocation. It clears
$w$ branchwise while preserving the correlation between the patch
address and its flag.

\paragraph{Local-address copies.}
Use one fanout rail with a temporary endpoint and $b$ storage sites
at each patch. For each low bit $r_i$, fan it out, CNOT each temporary
endpoint into its dedicated storage site, and run the fanout again
to clear the endpoints. Repeat this sequence at cleanup to erase
the stored copies. The broadcasts take $O(b)$ rounds. The rail
has length $O(G\sqrt K)$ because neighboring ports are
$O(\sqrt K)$ sites apart. The rail and the $Gb$ stored bits both
fit in $O(N)$ sites.

\paragraph{Binary prefix iterator.}
In every patch, a mobile packet contains \(g_p\), the \(b\) copied local-address bits, and prefix flags \(f_1,\ldots,f_b\).  For the current binary word \(u=u_1\cdots u_b\), maintain
\begin{align}
  f_0&=g_p,\label{eq:prefix-initial-flag}\\
  f_j&=f_{j-1}\wedge[r_j=u_j],\quad 1\le j\le b.\label{eq:prefix-flags}
\end{align}
Thus \(f_b=g_p\wedge[r=u]\) controls the local operator stored at slot \(u\).

For $K=1$ the packet contains just $g_p$, which controls the only slot.

After using slot \(u\), update the prefix to \(u+1\).  Let \(k_u\) be one plus the number of trailing ones in \(u\).  The two binary strings share their first \(b-k_u\) bits.  Clear the old suffix in reverse order and build the new suffix in forward order, using at most \(2k_u\) Toffolis.  Since
\begin{equation}
  \sum_{u=0}^{K-2}k_u
  \le \sum_{j=0}^{b-1}\frac{K}{2^j}<2K,
  \label{eq:trailing-ones-sum}
\end{equation}
initialization, all updates, and final cleanup use \(O(K)\) Toffolis per patch.
For $K=2^b$, the update sum $\sum_{u=0}^{K-2} k_u$ equals $2K-b-2$. Including $b$
initialization and $b$ final-erasure Toffolis gives
\begin{equation}
 T_{\mathrm{prefix,Toffoli}}=2b+2(2K-b-2)=4K-4,
 \qquad K\ge2,
 \label{eq:prefix-finite-count}
\end{equation}
and the count is zero for $K=1$. This counts only the prefix Toffolis.

\paragraph{Geometric visit order.}
The numeric order of $(y_{\mathrm{low}},x_{\mathrm{low}},t)$
visits all types at a site before moving through the row. It is the
order used in \cref{eq:trailing-ones-sum}. Returning from the end
of one row to the beginning of the next adds $O(\sqrt K)$ moves
per row, giving total Manhattan length $O(K)$ including the
return to port. Each step translates the $O(1+b)$-qubit packet
through a constant-width SWAP ladder. This takes $O(1+b)$
depth and uses only Clifford gates. Adding the $O(K)$ depth for
Boolean work and oracle uses gives iterator depth $O(K(1+b))$.

\paragraph{Physical scheduling and cleanup.}
At every numeric slot, execute all \(\chi\) global overlap-color subrounds.  The global coloring includes terms on opposite sides of patch boundaries, so gates within one subround have disjoint supports.  After the last slot, clear every prefix flag, return the packet to its port, and invoke the low-address fanouts again to clear all copies.  Recompute the coarse coordinate work, XOR each \(g_p\) to zero, and clean the coarse work once more.

\subsection{Tradeoff theorem}

\begin{theorem}[Dyadic-patch persistent-storage tradeoff]
\label[theorem]{thm:patch-tradeoff}
Consider a balanced two-dimensional spatially indexed Pauli family with fixed \(s,q,\rho,\chi\), addressed in ordinary binary.  Extend invalid coordinate and type labels by the identity as in \cref{eq:dyadic-padding}.  For every \(1\le B\le N\), there is an aligned dyadic patch size \(K=\Theta(B)\) and an exact nearest-neighbor dynamic implementation satisfying
\begin{align}
  \Dfull^{\mathrm{rot}}&=O(B\log B),\label{eq:patch-native-depth}\\
  \Dfull^{\mathrm{CT}}&=O\!\left(\log\log N+B\log B\right),\label{eq:patch-full-depth}\\
  \Tcount^{\mathrm{CT}}&=O(N),\label{eq:patch-t-resources}\\
  \Tdepth^{\mathrm{CT}}&=O(B),\label{eq:patch-t-depth}\\
  \Wpers&=O\!\left(\frac{N}{B}(1+\log B)\right),\label{eq:patch-storage-sites}\\
  \Qanci&=O(N).\label{eq:patch-ancillary-sites}
\end{align}
\end{theorem}

\begin{proof}
On the coarse grid, Theorem~II.5 gives $O(1)$ depth with
arbitrary single-qubit gates, $O(\log\log G)$ depth in Clifford+$T$,
and $O(G)$ $T$ gates and decoder sites. Stretching the coarse edges
and decoder connections costs $O(G\sqrt K)$ sites and leaves fanout
depth constant by Lemma~III.1. The broadcasts add $O(b)$ depth.

The $G$ parallel iterators take $O(K(1+b))$ depth, use $O(GK)$
$T$ gates, and have $O(K)$ $T$-depth. Each needs $O(K)$ corridor sites
and $O(1+b)$ packet sites. At the listed checkpoints it holds the patch
flag, low address, prefix flags, and $O(1)$ local work, giving
$\Wpers=O(G(1+b))$. Since $GK=\bar N=\Theta(N)$, the corridors,
broadcasts, and coarse decoder together use $O(N)$ sites.
Cleanup multiplies the depth and gate bounds by at most a constant.
Substituting $K=\Theta(B)$ gives the stated tradeoff.
\end{proof}

\begin{corollary}[Representative operating points]
\label[corollary]{cor:patch-points}
Up to constant-factor dyadic rounding, \cref{thm:patch-tradeoff} contains the following regimes.
\begin{center}
{\small
\setlength{\tabcolsep}{2.5pt}
\begin{tabular}{@{}llllll@{}}
\toprule
Patch scale \(B\) & \(\Dfull^{\mathrm{rot}}\) & \(\Dfull^{\mathrm{CT}}\) & \(\Tdepth^{\mathrm{CT}}\) & \(\Wpers\) & \(\Qanci\) \\
\midrule
\(1\) & \(O(1)\) & \(O(\log\log N)\) & \(O(1)\) & \(O(N)\) & \(O(N)\) \\
\(\Theta(\log N/\log\log N)\)
  & \(O(\log N)\)
  & \(O(\log N)\)
  & \(O(\log N/\log\log N)\)
  & \(O(N(\log\log N)^2/\log N)\)
  & \(O(N)\) \\
\(N\) & \(O(N\log N)\) & \(O(N\log N)\) & \(O(N)\) & \(O(\log N)\) & \(O(N)\) \\
\bottomrule
\end{tabular}
}
\end{center}
The last row uses one patch and has no coarse decoder.
\end{corollary}

A fault-tolerant assessment of the storage reduction would also need
the costs of storing logical states and reusing routing sites, including
code scheduling, factory placement, and measurement latency.

%% file: supplement/sections/two_type_budget.tex
\section{Finite-size resource budgets}
\label{sec:finite-size}
\subsection{Clifford+\texorpdfstring{$T$}{T} schedule}
\label{sec:clifford-t-schedule}
Let $L_x=L_y=L=2^k$ with $k\ge1$, $V=L^2$, and $N=sV$ for
a fixed number $s\ge2$ of term types. The type register has
$k_t=\lceil\log_2s\rceil$ bits and the full address has $a=2k+k_t$.
Both coordinate XOR decoders run once to compute their flags and
once to clear them. The type decoder uses $s$ equality tiles and
sets no flag for unused labels. With the seven-$T$ Toffoli
decomposition, Lemmas~III.4 and~III.5 give
\begin{align}
 B_{\mathrm{coord}}&=28L(k-1),\label{eq:finite-coord}\\
 B_{\mathrm{type}}&=14s(k_t-1).\label{eq:finite-type}
\end{align}
Fanout, alignment, corrections, and the controlled signed Paulis are
Clifford operations.

At each cell, first compute $w_{u,v}=r_{u,v}c_{u,v}$, then
$h_{u,v,\tau}=w_{u,v}q_{u,v,\tau}$ with one Toffoli per flag.
After applying the Pauli, clear all $h$ flags and then $w$. The
$2(s+1)V$ Toffolis therefore give
\begin{align}
 B_{\mathrm{local}}&=14(s+1)V,\label{eq:finite-local}\\
 T_{\mathrm{count}}^{\mathrm{SELECT}}&\leq
 B_{\mathrm{coord}}+B_{\mathrm{type}}+B_{\mathrm{local}}.
 \label{eq:finite-total}
\end{align}
In each forward or cleanup pass, first deliver the coordinate inputs
through the shared corner in separate Clifford stages (\cref{detail:app:global-connectors}).
Place the type decoder beside the address patch in its own constant-size
region. Its short Clifford connector and holding ports stay outside the
coordinate routes and are counted in $Q_t$. Copy the type bits
into this region after the corner transfers and before the equality
tiles start. During cleanup, the
returned coordinate and type boundary flags are in their respective
input ports before this pass starts. Run each decoder through its
Clifford preparation for the $T$ layer, then hold the ready registers
inside their own regions until all decoders are ready. The coordinate
and type $T$ and $T^\dagger$ gates act on disjoint tile wires, including
their Toffoli work qubits, and can run in the same layer. Complete the
Clifford corrections and return transports before reusing any ports. Each local pass uses one layer for $w$ and $s$ sequential
layers for the $h$ flags, whose Toffolis share controls at a cell.
Compute and cleanup together give
\begin{equation}
 T_{\mathrm{depth}}^{\mathrm{SELECT}}\leq 2s+4.
 \label{eq:finite-T-depth}
\end{equation}
For seven types the equality calls use
$4(\lceil\log_2 k_*\rceil-1)$ adaptive measurement--correction pairs
across the two passes using concurrent equality tiles, with
$k_*=\max\{k,3\}$. The 18-layer bound in the main article uses this
aligned schedule. Equation~\eqref{detail:eq:finite-select-depth} uses
a serial interface schedule to bound complete depth. The $L=2$
compiled instance in \cref{sec:dynamic-instance} also has 18 $T$ layers, but its one-bit
coordinate decoders require only Clifford gates.

At the term-flag checkpoint there are $(3+2s)V+2L+s$ Boolean
registers: $2V$ coordinate copies, $sV$ type copies, $V$ intersection
flags, $sV$ term flags, and $2L+s$ boundary flags. The site bound in
\Cref{supp:layout-details} also counts Bell pairs, Toffoli ancillas, and routing and
compilation regions.

\subsection{Two-type example}
\begin{table}[H]
\centering\small
\caption{Clifford+$T$ budgets for $s=2$, including cleanup.
The type decoder is Clifford. The bounds follow from
Eqs.~\eqref{eq:finite-coord}--\eqref{eq:finite-total}.}
\label{tab:finite-size}
\begin{tabular}{rrrrrrr}
\toprule
$L$ & $V$ & $N$ & $a$ & $B_{\mathrm{coord}}$ & $B_{\mathrm{local}}$ & Total bound\\
\midrule
4 &16 &32 &5 &112 &672 &784\\
8 &64 &128 &7 &448 &2688 &3136\\
16 &256 &512 &9 &1344 &10752 &12096\\
32 &1024 &2048 &11 &3584 &43008 &46592\\
64 &4096 &8192 &13 &8960 &172032 &180992\\
\bottomrule
\end{tabular}
\end{table}
The finite ledgers and the scripts that enumerate the Toffoli events
and tree heights are included in \path{supplement/}.

%% file: supplement/sections/comparison.tex
\section{Depth comparisons}
\label{app:related-work-comparison}

\subsection{Circuit models and depth metrics}
Table~I compares methods under their respective
interfaces. Here $M$ is the address-table size, corresponding to
the indexed-entry count in Table~I, and $n$ is the data-register width.
For a fully padded binary table, $M=2^a=\Theta(N)$ at fixed dimension.

The serial unary-iteration schedule takes $\Theta(M)$ sequential
steps. Babbush \emph{et al.} give $4M-4$ $T$ gates, logarithmic
iterator work, and parallel schedules with the same $T$ count
\cite[Secs.~III.A and III.C]{Babbush2018ElectronicSpectra}.
Yoshioka \emph{et al.} give $T$-depth $O(M/b+\log M)$ with $b$
threads \cite[Supplementary Fig.~22(b)]{Yoshioka2024Crossover}.

On abstract connectivity, Zhang, Li, and Yuan's tree circuit uses
$O(\log(nM))$ depth and $O(nM)$ ancillary qubits, including routing and
cleanup~\cite[Lemma~1 and Sec.~III of the arXiv supplement]{ZhangLiYuan2022PUM}.
For Pauli entries, the routing gates and controlled single-qubit Pauli
operations have constant-depth exact Clifford+$T$ decompositions.
The resulting Clifford+$T$ circuit therefore retains the depth bound.
Zhang and Yuan give Clifford+$T$ circuit depth
$O(Mn\log A_{\rm aux}/A_{\rm aux})$ for
$\Omega(\log M+n)\le A_{\rm aux}\le O(Mn)$ ancillary qubits
\cite[Theorem~4]{ZhangYuan2024Access}. For $n,M=\Theta(S)$ this
gives $O(\log S)$ depth with $\Theta(S^2)$ qubits and $O(S\log S)$
depth with $\Theta(S)$ qubits.

Low, Kliuchnikov, and Schaeffer's binary-to-indicator XOR oracle
uses $M$ output flags and $O(\log^2 M)$ depth for its general construction on abstract
connectivity \cite[Appendix~C, Theorem~1]{LowKliuchnikovSchaeffer2024Lookup}.
With $M=2^a=\Theta(N)$, computing the flags, applying a fixed number
of Pauli color rounds, and clearing the flags gives the same depth
order and $O(M)$ flag work. The clean-workspace specialization in \cref{sec:indicator-comparison} uses $O(M)$ work qubits and gives the bound reported in Table~I.

Boyd partitions the Pauli terms into linearly independent commuting sets.
The depth reduction depends on their average size. Suitable independent control strings take
$O(\log a)$ depth on an $a$-bit register. Local comparison also
requires routing and resource preparation
\cite[Secs.~2.3--3.2]{Boyd2023ParallelLCU}. Della Chiara \emph{et al.}
give two Clifford layers with $2n$ supplied check bits, with
left/right PREPARE and compact-index conversion counted separately
\cite[Sec.~III.B, Eqs.~(17)--(22)]{DellaChiara2025LCU}.
Steudtner and Wehner use a unary coefficient register of $O(M)$
qubits for $O(\log M)$ abstract depth \cite{SteudtnerWehner2020NoToffoli}.
On abstract connectivity Wan's fixed-arity fermionic circuits use
$O(\log^2 n)$ Clifford layers, $O(\log n)$ $T$ layers, and no
work ancillas \cite[Sec.~2.3]{Wan2021SelectH}.

Zhu \emph{et al.} give single-bit query depth
$O((M/\lambda_{\rm lookup})\log M)$ with preshared long-range
entanglement. Setting $\lambda_{\rm lookup}=M$ gives $O(\log M)$
query depth with $O(M)$ source-defined qubits. Resource generation,
distillation, and extra resets are separate \cite[Table~I]{ZhuSundaramLow2025Lookup}.
Rosenbaum maps abstract depth $D$ to $O(D)$ local dynamic depth
with $O(n^2)$ routing width, including Bell preparation and returning
logical wires \cite{Rosenbaum2013NearestNeighbor}.

\subsection{Audit of the generated Heisenberg schedules}
\label{sec:heisenberg-generator-audit}
Hamada, Suzuki, and Tokunaga benchmark a 32-thread SELECT circuit
at $16\times16$ \cite[Sec.~4.2]{HamadaSuzukiTokunaga2026Routing}.
We use the generator released by Hamada \emph{et al.}
\cite{HamadaEtAl2026Spacetime} with the padded open-grid Pauli table at $J=B_z=1$,
with no global control. The binary address code for input $(x,y,t)$ is $tV+yL+x$. Its $2048$ labels comprise $1696$
nonidentity entries, $96$ boundary identities, and $256$ unused type
labels. The serial circuit uses the generator's sawtooth routine for
the traversal of Babbush \emph{et al.} and visits all $2048$ labels,
including the identity entries
\cite[Sec.~III.A, Figs.~4--7]{Babbush2018ElectronicSpectra}.

The verification propagates the reversible gate list's address
predicates through its XOR updates. It checks the Pauli action and
the return of the address and work bits on every label. One reused
work qubit is the clean target of $1024$, $32$, and $16$ temporary
AND computations in the serial, 32-thread, and 64-thread schedules,
respectively. The released \texttt{process\_SELECT} decomposition
places three $T$ or $T^\dagger$ gates on that target per computation,
apart from its magic-state preparation. Gates on this qubit occupy
distinct logical $T$ layers, giving lower bounds of $3072$, $96$,
and $48$ for the emitted schedules. The serial depth bound applies to
the generator's gate decomposition.
The generator is pinned to commit
\href{https://github.com/quantum-programming/lattice_surgery/tree/8da43d59aed0247355d23ad3ee518e3a77a4fa9a}{\texttt{8da43d59}}.
The accompanying archive includes the audit script
\path{supplement/verification/heisenberg_peer_benchmark.py}
and its outputs in \path{supplement/results/}.

\subsection{Clean-ancilla indicator SELECT circuit}
\label{sec:indicator-comparison}
The clean-ancilla indicator construction of Low \emph{et al.}
computes two half-address indicators in parallel
\cite[Appendix~C, Theorem~1]{LowKliuchnikovSchaeffer2024Lookup}.
It makes disjoint control copies with CNOT trees, applies one
Toffoli on each output, and reverses the copies and half-address
computations. On disjoint triples the Toffolis use one $T$ layer
\cite{Selinger2013TDepth}. Thus the $T$-depth bound for one indicator
call is $F(1)=0$ and $F(a)=2F(\lceil a/2\rceil)+1$ for $a\ge2$.
At $a=11$, $F(11)=15$. The SELECT oracle uses two indicator calls
with controlled Paulis between them, giving a logical $T$-depth
upper bound of $30$ in \cref{tab:heisenberg-peer}.

The CNOT trees give the abstract-depth recurrence
$D(a)\le 2D(\lceil a/2\rceil)+O(a)$, so $D(a)=O(a\log a)$.
The merge at the top uses $O(2^a)$ clean bits for copied controls
and Toffoli work, which also bounds the work across smaller recursive
calls. For $2^a=8V$, the resulting depth and work bounds are
$O(\log V\log\log V)$ and $O(V)$ before routing.

%% file: supplement/sections/layout_details.tex
\section{Layout, scheduling, and resource bounds}
\label{supp:layout-details}

\begin{figure}[H]
\centering\includegraphics[width=.88\linewidth]{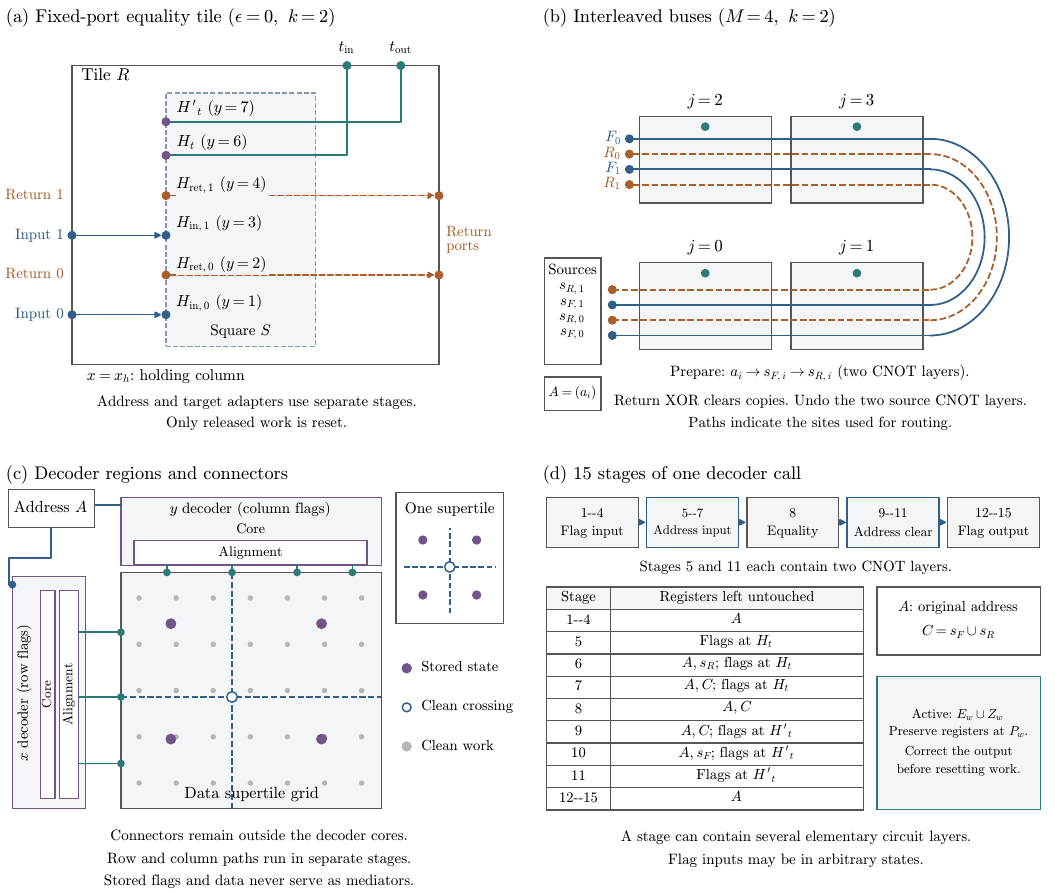}
\caption{Decoder layout and schedule.
(a) Fixed-port equality tile for $\epsilon=0$, $k=2$.
(b) Interleaved forward (solid blue) and return (dashed orange)
paths for four word modules. (c) Decoder regions and address
connectors outside the data grid, with stored registers off the tracks.
(d) Stage groups and idle registers from \cref{detail:tab:decoder-live-windows}.
A stage can contain several circuit layers. Reset follows correction
at the declared output port. The panels are schematic.}
\label{fig:layout-contract}
\end{figure}

Figure~\ref{fig:layout-contract} shows the fixed ports, routing paths,
and decoder stages used in the coordinate construction.

\subsection{Fixed-port equality tile}
\label{detail:app:macrocell}

The exact AND circuit of Zi \emph{et al.} has
$w_{\rm rot}(k)=O(k\log k)$ live wires in the equality oracle,
including controls, temporary output, and target
\cite[Lemma~4.11]{Zi2026HammingWeight}. To clear the temporary
output, run the logical inverse with fresh measurements and
corrections. The Clifford+$T$ tree has $w_{\rm CT}(k)=O(k)$ live wires,
including Bell halves and four Selinger ancillas per parallel Toffoli.
In the upward pass each parent needs at most two conditional CNOTs
and a bounded number of $X$ gates. Different parents use disjoint
triples. The downward pass uses disjoint CZs within each level.
Each level thus has a bounded number of basic-gate layers.

For gate set $\mathcal B$, choose
\begin{align}
  n&=\max\{w_{\mathcal B}(k)+2,2k+8\},\label{detail:eq:compilation-side}\\
  x_h&=2k+6,\label{detail:eq:holding-column}\\
  b&=x_h+n+8.\label{detail:eq:macrocell-side}
\end{align}
The tile is $R=[0,b-1]^2$, with compilation square
$S=[x_h,x_h+n-1]\times[0,n-1]$. Store the live wires in its first
column between layers, with all other sites clean. In each layer
use Rosenbaum's injections to route participants to adjacent
first-row sites, apply the disjoint gates, and teleport the wires
back to the first column \cite[Theorems~1.1 and~1.5]{Rosenbaum2013NearestNeighbor}.
Choose nonzero destination columns so the extra condition for
column zero is unnecessary. To permute the holding sites, use the
same round trip with the return injection aimed at the prescribed
rows. Each layer has constant dynamic depth and uses $O(n^2)$
reserved sites, with Bell preparation, correction, and mediator reset.
A spectator in the square is included as an identity wire or placed
off every active mediator path. Localize the Clifford layers before
and after Selinger's $T$ layer to keep that layer simultaneous.

For $\epsilon\in\{0,1\}$ define $\rho_\epsilon(\ell)=\ell$ if $\epsilon=0$ and $2k-1-\ell$ otherwise. The external ports are
\begin{align}
 p_i^{\rm in}&=(0,1+\rho_\epsilon(2i)),\\
 p_i^{\rm ret}&=(b-1,1+\rho_\epsilon(2i+1)),\quad 0\le i<k,\\
 t^{\rm in}&=(x_h+n+2,b-1),\\
 t^{\rm out}&=(x_h+n+4,b-1).
\end{align}
The holding sites for address inputs and returns have the port
ordinates above and column $x_h$. In their respective stages the
wires travel horizontally between the boundary and the holding
column. The target holding sites are $(x_h,2k+2)$ on input and
$(x_h,2k+3)$ on output. Connect them to $t^{\rm in}$ and
$t^{\rm out}$ along their holding rows and port columns.
Run target input, address input, address return, and target output
in separate stages. The address paths in each stage are disjoint
and lie below the parked target. The target adapters operate
while the address paths are clean.

Consequently the fixed-port equality tile has side $b_{\rm rot}=O(k\log k)$, reserved area $O(k^2\log^2 k)$, and constant circuit depth with arbitrary single-qubit gates. The Clifford+$T$ equality tile has $b_{\rm CT}=O(k)$, area $O(k^2)$, circuit depth $O(\log k)$, $T$-count at most $7(k-1)$ and $T$-depth at most one. All sites other than the return and target-output ports are reset.

\paragraph{Port index.}
The coordinates below use $k$ for the tile's input width, $b$ for
its side length and $x_h$ for its holding column. The thread count
used in benchmark comparisons is defined separately.
\begin{center}\small
\begin{tabular}{ll}
\toprule
Element & Position or definition\\
\midrule
Address input / return & $(0,1+\rho_\epsilon(2i))$ / $(b-1,1+\rho_\epsilon(2i+1))$\\
Target input / output & $(x_h+n+2,b-1)$ / $(x_h+n+4,b-1)$\\
Target holding sites & $(x_h,2k+2)$ / $(x_h,2k+3)$\\
Compilation work & $[x_h,x_h+n-1]\times[0,n-1]$\\
Flag input / output lanes & $y^I_{u,v}$ and $y^O_{u,v}$ in \cref{detail:app:flag-lanes}\\
\bottomrule
\end{tabular}
\end{center}

Zi \emph{et al.} use arbitrary single-qubit gates~\cite[Lemma~4.11]{Zi2026HammingWeight}.
Their clean-target AND is computed into temporary work for the XOR
interface above, followed by its logical inverse. Tserkis \emph{et al.}~\cite[Sec.~III]{Tserkis2026MCT} supply the Bell-linked logical decomposition used in
the Clifford+$T$ branch. The Bell pairs are prepared within the
counted tile, and the upward and downward corrections run before
resetting their corresponding ports.

\subsection{Interleaved forward and return snakes}
\label{detail:app:snakes}
Let $m_{\rm out}$ be the number of decoder output flags, as in
Lemma~III.5. For $m_{\rm out}\ge2$, put
\begin{align}
  k&=\lceil\log_2 m_{\rm out}\rceil,\label{detail:eq:decoder-bits}\\
  s_0&=\lceil\sqrt{m_{\rm out}}\rceil,\label{detail:eq:decoder-columns}\\
  r&=\lceil m_{\rm out}/s_0\rceil,\label{detail:eq:decoder-rows}\\
  P&=rs_0<m_{\rm out}+s_0,\label{detail:eq:padded-cells}\\
  q&=2k.\label{detail:eq:snake-count}
\end{align}
Let $b$ be the chosen equality tile side and set
\begin{align}
  W&=b+2,\label{detail:eq:macrocolumn-spacing}\\
  H&=b+2s_0+8,\label{detail:eq:macrorow-spacing}\\
  X_c&=2q+8,\label{detail:eq:module-offset}\\
  X_v&=X_c+vW,\label{detail:eq:macrocolumn-position}\\
  Y_u&=uH,\label{detail:eq:macrorow-position}\\
  X_R&=X_c+s_0W-3.\label{detail:eq:module-right-edge}
\end{align}
Macrocell $j=us_0+v<m_{\rm out}$ occupies
$[X_v,X_v+b-1]\times[Y_u,Y_u+b-1]$ and uses $\epsilon=u\bmod2$. Remaining cells are empty. Assign label $\ell=2i$ to the forward path $F_i$ and $\ell=2i+1$ to the return path $R_i$. In macro-row $u$ its horizontal segment has ordinate
\begin{equation}
  y_u(\ell)=Y_u+1+\rho_{u\bmod2}(\ell).\label{detail:eq:snake-row}
\end{equation}
Define turn columns
\begin{align}
  x_R(\ell)&=X_R+2(q-1-\ell)+2,\label{detail:eq:snake-right-turn}\\
  x_L(\ell)&=X_c-2\ell-2.\label{detail:eq:snake-left-turn}
\end{align}
Row zero starts at $x=1$ and runs to $x_R(\ell)$; later even rows run from $x_L(\ell)$ to $x_R(\ell)$, and odd rows run from $x_R(\ell)$ to $x_L(\ell)$. In the last row stop at $X_R$ if even and $X_c$ if odd. Between consecutive rows add the vertical segment at the right turn column for an even row and the left turn column for an odd row. This defines $2k$ complete paths.

At a right turn, increasing $\ell$ raises the starting ordinate
and moves the turn column left. In the next row the ordinate
order reverses. These inequalities put every vertical segment
outside the horizontal segments of the other labels at both
ends. The reflected inequalities give the same result at a left
turn. Distinct labels use different rows and turn columns, so
the $2k$ paths are pairwise vertex-disjoint. Every address port
lies on its assigned path. The target stays above the bus rows,
and the bus mediators in the compilation square are clean by
the time the equality circuit starts.

The original address site and two ancillary sources are
\begin{align}
  a_i&=(0,2i+1),\label{detail:eq:original-address-site}\\
  s_{F,i}&=(1,2i+1),\label{detail:eq:forward-source-site}\\
  s_{R,i}&=(1,2i+2).\label{detail:eq:return-source-site}
\end{align}
Two local CNOT layers, $a_i\to s_{F,i}$ and $s_{F,i}\to s_{R,i}$, prepare coherent copies. Apply Lemma~III.1 on all forward snakes, run every equality tile in parallel, then apply the same XOR fanout from $s_{R,i}$ on each return snake. Each returning copy equals $a_i$, so it is cleared even when entangled with flags and data. Finally undo the two source CNOT layers. This uses $2k$ ancillary source sites and no uncounted connection from a small address patch to a remote bus entry.

\subsection{Flag lanes and alignment}
\label{detail:app:flag-lanes}
For cell $(u,v)$ reserve flag input/output lanes
\begin{align}
  y^I_{u,v}&=Y_u+b+1+v,\label{detail:eq:flag-input-lane}\\
  y^O_{u,v}&=Y_u+b+s_0+3+v.\label{detail:eq:flag-output-lane}
\end{align}
Use adapter columns $x^I_{u,v}=X_v+x_h+n+2$ and
$x^O_{u,v}=X_v+x_h+n+4$. Each flag enters horizontally from
alignment along $y^I$ and descends along $x^I$ to $t^{\rm in}$.
It leaves through $t^{\rm out}$, going up along $x^O$ and
across $y^O$. Horizontal lanes have distinct rows, and the
vertical adapters lie in distinct cell columns or disjoint
macro-row intervals. Run the horizontal and vertical moves in
separate stages, resetting the mediators between them.

Let $Y_{\rm mod}=rH$, $X_A=X_R+2q+6$ and
$L_A=C_A\max\{Y_{\rm mod}+2,4P+16\}$. Here $C_A\ge1$ is a fixed constant large enough for the chosen Clifford cluster translation and boundary adapters. The alignment square
$[X_A,X_A+L_A-1]\times[0,L_A-1]$ has area $O(m_{\rm out}^2)$. Its left boundary meets the specified input and output lanes and its right boundary provides $m_{\rm out}$ consecutive external flag ports. A fixed Clifford permutation transports arbitrary external flags to the input lanes before decoding and returns output flags afterward. Compile this specified $O(m_{\rm out})$-wire permutation using Lemma~III.2, padding its cluster and boundary adapters by a constant factor within the reserved square. Initial and final alignment reuse reset workspace; the right boundary is clean between them. The interface implements an XOR oracle for arbitrary external flags,
including nonzero and entangled flag states.

The bus layout has width $O(\sqrt{m_{\rm out}}\,b+k)$ and height
$O(m_{\rm out}+\sqrt{m_{\rm out}}\,b+b)$. In both gate sets $\sqrt{m_{\rm out}}\,b=O(m_{\rm out})$,
since $b_{\rm rot}=O(\log m_{\rm out}\log\log m_{\rm out})$ and
$b_{\rm CT}=O(\log m_{\rm out})$. Thus the layout and alignment fit
in the $O(m_{\rm out}^2)$ rectangular cover in
\cref{detail:eq:finite-decoder-cover}. Although a bus can have
length $\Theta(m_{\rm out}b)$, its dynamic depth is constant by
Lemma~III.1. The stage order and reset conditions are in
\cref{detail:tab:decoder-live-windows}. For $m_{\rm out}=1,2$ the logical
maps use only a fixed NOT and controlled Clifford gates, respectively.
Unused binary labels match no cell.

\subsection{Data supertiles and live-state invariant}
\label{detail:app:supertile}
Reserve separate stored ports for coordinate and type copies,
term flags, and data within each constant-size supertile.
Run coordinate distribution in the order $\mu=1,\ldots,d$,
then type distribution, conjunctions, and the colored operators.
Each distribution path uses its declared endpoints and clean
mediators. Place idle registers off the path and reset the
mediators after use. Distinct coordinate directions have
separate stored ports. They use crossing sites in separate stages.
A constant enlargement gives room for short local adapters, and
the coloring can be refined for the enlarged supports. Including
cleanup, this uses $2d+O(s+\chi)$ stages and counts every
mediator in $Q_{\rm anci}$.

\subsection{Decoder-to-axis connectors}
\label{detail:app:global-connectors}
Place each decoder in an $O(L_\mu)$-side square beside its
axis, with its ordered output boundary facing the corresponding
stored ports. Give it a strip of width $O(k_\mu)$ and length
$O(L_\mu)$ outside the core and flag boundary. Parallel paths with
nested turns at distinct columns carry copies from the common
address patch. A corner Clifford adapter of area $O(\log^2 N)$
orders the bits at the decoder inputs. Repeat the XOR fanout to
erase the copies after each decoder call. Boundary flags stay at
separate sites while the strip is active.

In 2D place the decoder squares beside different edges of the
enlarged data grid. In fixed higher dimension place the squares
in offset coordinate planes and schedule shared-corner adapters
separately. The strips and corner require
$O(\sum_\mu k_\mu L_\mu+\log^2 N)$ sites, in addition to the
$O(\sum_\mu L_\mu^2)$ decoder sites. Both bounds are $O(N)$ on
balanced boxes of fixed $d\ge2$.

\subsection{Parallel full-word equality with fixed data ports}
\label{detail:app:parallel-full-word}
For the first row of Table~III, place the
decoder $D_{m_{\rm out}}$ of Lemma~III.5, specialized to $m_{\rm out}=N$, outside the fixed $L\times L$ data
grid. Orient its ordered flag boundary toward the data and label the
ports $f_{r,c}$ in row-major order, so that the $L$ ports for a fixed
column $c$ occur in increasing row order $r$. The decoder occupies
$O(N^2)$ sites. An exterior address connector as in
\cref{detail:app:global-connectors} carries the $a$ coherent address bits
to the decoder and clears the copies on each invocation. Its footprint
is $O(aN+a^2)$ and its dynamic depth is constant.

Use one horizontal rail per data row, with a short spur to the data
port of each supertile on that row. The data remain in their declared
positions. Between the decoder boundary $x=0$ and the start of the
rails $x=W$, reserve a corridor of width $W=O(L)$ and height $O(N)$.
Translate the decoder in the vertical direction so that every source
ordinate $y^{\rm src}_{r,c}$ lies above every rail ordinate
$y^{\rm rail}_r$. Take both sets of ordinates to increase with $r$ for
fixed $c$. In the stage for column $c$, choose distinct increasing turn
columns $0<x_0<\cdots<x_{L-1}<W$, with constant guard spacing. The path
from $f_{r,c}$ goes horizontally to $x_r$, vertically down to
$y^{\rm rail}_r$, then horizontally along the rail and through the spur
to data site $(r,c)$.

For $r<r'$, the turn at $x_r$ stops below the source horizontal segment
of $r'$, and the turn at $x_{r'}$ stops above the rail segment of $r$.
The other pairs of horizontal and vertical segments have disjoint
column ranges. Thus the $L$ paths are vertex-disjoint in each stage.
Unselected flags stay on the decoder boundary, and data outside column
$c$ stay off the rails. Apply the one-target case of Lemma~III.1
on all $L$ paths, including resource preparation, corrections and
mediator reset. These are Clifford operations of constant dynamic depth.
Reuse the same reserved region for the next column. After $L$ stages,
invoke the same decoder again to clear the flags coherently.

Each of the two decoder calls uses at most $7N(a-1)$ $T$ gates and has
circuit depth $O(\log a)$. Adding the column stages gives
$O(L+\log a)$ circuit depth. The decoder, connector, corridor, and
data-grid rails together reserve $O(N^2+NL)$ ancillary sites, using
$a=2\log_2L=O(L)$.

\subsection{Composition of decoder stages}
\label{detail:app:window-composition}

\label{app:semantics}
Under Definition~II.3, corrected branches $\alpha_mU$ and
$\beta_nV$ compose to $\beta_n\alpha_mVU$. The input-independent
scalars give the unitary channel induced by $VU$, including on entangled inputs.

For cleanup, consider a Boolean XOR oracle
\begin{equation}
 O_f:\ket{x}\ket{y}\longmapsto\ket{x}\ket{y\oplus f(x)}.
 \label{eq:xor-oracle}
\end{equation}
It is self-inverse. If the intervening operation preserves $x$ and
uses $f(x)$ only as a control, a second exact dynamic call clears
the work register even for superposed inputs. This applies to
fanout with $f(x)=(x,\ldots,x)$.

\begin{lemma}[Composition with idle registers]
\label[lemma]{detail:lem:occupied-window-composition}
At the start of stage $w$, partition the reserved sites into logical
endpoints $E_w$, sites $P_w$ holding idle logical registers, and clean work $Z_w$. Suppose
that (i) the invoked primitive acts only on $E_w\cup Z_w$ and has a
nearest-neighbor branchwise-unitary implementation with declared output
ports; (ii) primitives run in parallel have disjoint quantum supports;
and (iii) after all record-dependent corrections, every site released as
work is measured and reset, or coherently returned to $\ket0$, before it
is reused. A stored logical state may change its site only through a
declared transport primitive. Then a sequence of such stages implements
the product of their logical maps on arbitrary inputs, including inputs
entangled with the idle registers or an external reference. Its circuit depth
is at most the sum of the stage depths, with the maximum taken over
disjoint primitives within a stage. Its ancillary site count is at most the cardinality of the union
of the stages' reserved ancillary-site sets.
\end{lemma}

\begin{proof}
In branch $m$ the corrected Kraus operator on the input subspace
is $\gamma_m(U_w\otimes I_{P_w})$ with the prescribed output
placement and clean work. Input independence of $\gamma_m$ gives
the same identity for entangled inputs. The operators tensor
together within a stage and compose across stages. Each reset establishes the clean-work
condition of the next stage.
\end{proof}

A path's source, targets, and output ports belong to $E_w$.
The other sites belong to $Z_w$. Place stored copies in $P_w$
when idle, including copies that are entangled with the data.

\paragraph{Decoder interfaces.}
Translate the equality tile holding sites by $(X_v,Y_u)$ and write
$H^{\rm in}$ and $H^{\rm ret}$ for its even- and odd-label address
holding sets. Write $H_t=(X_v+x_h,Y_u+2k+2)$ and
$H'_t=(X_v+x_h,Y_u+2k+3)$. The equality tile comparison includes its final
holding-site permutation, so its logical outputs are exactly
$H^{\rm ret}$ and $H'_t$. Let $e^I,e^O$ be the flag-lane sites on the
alignment square's left boundary, and let
$v^I=(x^I_{u,v},y^I_{u,v})$ and
$v^O=(x^O_{u,v},y^O_{u,v})$. All flag transports move an arbitrary
flag state; none assumes zero flags. Table~\ref{detail:tab:decoder-live-windows}
lists every decoder stage. $A$ denotes the unchanged original address;
$C$ denotes both ancillary source sets. The last column lists the
registers left untouched during the stage across all cells.

\begin{table}[H]
\centering\footnotesize
\caption{Live-state interfaces for one complete decoder call. The active
work consists only of zeroed sites of the named decoder region, paths, or square,
besides the declared endpoints. Each row ends with its corrections and
the reset of released work. Registers outside the decoder region remain idle throughout.}
\label{detail:tab:decoder-live-windows}
\begin{tabularx}{\textwidth}{@{}P{.06\textwidth}P{.26\textwidth}P{.40\textwidth}Y@{}}
\toprule
$w$ & Primitive & Register locations after the stage & Registers left untouched \\
\midrule
1 & Initial alignment & External flags move to $e^I$ & $A$ \\
2 & Horizontal flag input & Flags move $e^I\to v^I$ & $A$ \\
3 & Vertical flag input & Flags move $v^I\to t^{\rm in}$ & $A$ \\
4 & Target input adapter & Flags move $t^{\rm in}\to H_t$ & $A$ \\
5 & Two source CNOT layers & $s_{F,i}=s_{R,i}=a_i$ & Flags at $H_t$ \\
6 & Forward fanout & Address copies at $p_i^{\rm in}$ & $A,s_R$, flags at $H_t$ \\
7 & Address input adapter & Copies move $p^{\rm in}\to H^{\rm in}$ & $A,C$, flags at $H_t$ \\
8 & Parallel equality & Copies at $H^{\rm ret}$; XOR flags at $H'_t$ & $A,C$ \\
9 & Address return adapter & Copies move $H^{\rm ret}\to p^{\rm ret}$ & $A,C$, flags at $H'_t$ \\
10 & Return XOR fanout & All return address copies become zero & $A,s_F$, flags at $H'_t$ \\
11 & Two source cleanup CNOTs & $C$ becomes zero & Flags at $H'_t$ \\
12 & Target output adapter & Flags move $H'_t\to t^{\rm out}$ & $A$ \\
13 & Vertical flag output & Flags move $t^{\rm out}\to v^O$ & $A$ \\
14 & Horizontal flag output & Flags move $v^O\to e^O$ & $A$ \\
15 & Final alignment & Flags return to the external ordered ports & $A$ \\
\bottomrule
\end{tabularx}
\end{table}

Flag input precedes address fanout, and flag output follows address
cleanup. While either bus is active, $H_t$ and $H'_t$ lie above its
paths. The forward and return buses have disjoint supports, including
their sources. During comparison the live wires inside the square
are precisely those of the equality circuit. Release each teleportation
input only after its corrected output reaches the specified port.

Stage 8 preserves the address and toggles $f_j$ by $[a=j]$. Stages 10
and 11 clear the returning copies and source copies in that order,
also for entangled flags by \cref{app:semantics}. For an address value $a\ge m_{\rm out}$ every
predicate is zero and the same cleanup applies.

\paragraph{Global composition.}
Connector stages leave the output flags at separate boundary
sites. Coordinate decoders can run in parallel once the shared
corner is clear. Inside the data grid, each distribution stage
leaves the other directions' stored ports idle. Conjunctions
preserve the coordinate and type copies, and the colored
operators preserve the term flags. Cleanup clears the term flags
and local conjunction work, then the type copies, coordinate
copies, and boundary flags, in that order. The same schedule
handles invalid type labels, for which all term flags are zero.
The argument uses the cited primitive interfaces and the
declared paths and ports.

\subsection{Parameterized resource bounds}
\label{detail:app:parameter-ledger}

Let $a,h,v,t,p,f,c$ bound the depth of alignment, horizontal
flag transport, vertical flag transport, target adaptation,
address adaptation, bus fanout, and one local CNOT layer,
respectively. Include preparation, measurement, correction, and
reset in each bound. Let $e_{\mathcal B}(k)$ bound the depth of
an equality tile in gate set $\mathcal B$, including negative
controls and the final port permutation. All $m_{\rm out}$ equality tiles
run together in stage 8. The 15 stages give
\begin{equation}
\begin{aligned}
 D_{\rm dec}^{\mathcal B}(m_{\rm out})
 &\le 2(a+h+v+t+p+f)\\
 &\quad+4c+e_{\mathcal B}(k),\qquad m_{\rm out}\ge2.
\end{aligned}
 \label{detail:eq:finite-decoder-depth}
\end{equation}
The $m_{\rm out}=1$ case costs one local $X$ layer. The asymptotic depths
$e_{\rm rot}(k)=O(1)$ and $e_{\rm CT}(k)=O(\log k)$ correspond
to the two gate sets. Numerical interface constants would require
compiling the fixed-port circuits.

To bound the sites, use the live-wire bounds of
\cref{detail:app:macrocell} and choose $C_A$ large enough for
the alignment compiler and boundary adapters. A rectangular
cover for the coordinates in
\cref{detail:app:snakes,detail:app:flag-lanes} is
\begin{align}
 L_A&=C_A\max\{rH+2,4P+16\},\label{detail:eq:alignment-side}\\
 Q_{\rm dec}^{\mathcal B}(m_{\rm out})
 &\le (X_A+L_A)\max\{rH,L_A\}.
 \label{detail:eq:finite-decoder-cover}
\end{align}
The cover includes the buses, sources, flag lanes, alignment,
tiles, gaps, and local address sites. It is $O(m_{\rm out}^2)$ for fixed
$C_A$ and upper bounds the ancillary count.

For the SELECT circuit on an $L_x\times L_y$ grid let $V=L_xL_y$,
$k_\mu=\lceil\log_2L_\mu\rceil$, and
$k_t=\lceil\log_2s\rceil$. Let $g_\mu$ bound one preparation or
cleanup of an address connector, including its shared-corner adapter;
$z_\mu$ one decoder-to-axis flag transport; $b_\mu$ one coordinate
distribution stage; $b_t$ one type distribution; $d_t$ the type
decoder; $j_\cap$ the shared row--column conjunction subround; $j_\tau$
one subsequent type-conjunction subround; and $o_\ell$ one compiled
operator-color subround. This is the shared-intersection implementation
used by the finite $T$ ledger: first compute $w_{u,v}=r_{u,v}c_{u,v}$,
then $h_{u,v,\tau}=w_{u,v}q_{u,v,\tau}$. Its cleanup erases all $h$ before
$w$, so the shared conjunction is counted twice as well. The
deliberately serial interface
schedule above, with the coordinate decoders parallel, gives
\begin{align}
 D_{\rm SELECT}\le 2\biggl[&2\sum_{\mu=x,y}g_\mu
 +\!\max_{\mu=x,y}\!D_{\rm dec}(L_\mu)\nonumber\\
 &+\sum_{\mu=x,y}z_\mu+d_t
 +\sum_{\mu=x,y}b_\mu\nonumber\\
 &+s b_t+j_\cap
 +\sum_{\tau=0}^{s-1}j_\tau\biggr]
 +\sum_{\ell=1}^{\chi}o_\ell.
 \label{detail:eq:finite-select-depth}
\end{align}
Every summed stage is sequential because it can share a source,
stored-port adapter, or local control; disjoint paths or cells within
that stage are parallel. In this serial interface schedule, each pass
counts type decoding $d_t$ after the coordinate decoder calls and
their output transports. This full-depth bound uses separate
decoder windows. For the $T$-depth bound in \cref{sec:clifford-t-schedule}, the private
type-decoder region holds its prepared wires until the coordinate
tiles are ready, and their disjoint $T$ layers are aligned. A serial
decoder schedule would budget up to $2s+6$ $T$ layers when both
the coordinate and the type decoders need a $T$ layer. Forward and
cleanup reuse sites after the preceding reset barrier.

Let $A_{\mathrm{tile}}$ be the total ancillary sites of one enlarged
supertile, including its stored ports and temporary local and routing
work. Let the address strips have width at most
$c_w k_\mu$ and length at most $c_\ell L_\mu$, a shared-corner region
have at most $A_c(k_x+k_y+k_t+1)^2$ sites, and each axis adapter use at
most $A_zL_\mu^2$ sites. The last allowance permits a separate
conservative Clifford alignment region if short local boundary lanes
have not been explicitly compiled. With $Q_t$ reserved type-decoder
sites, a sum of covers is
\begin{align}
 Q_{\rm anci}\le &\sum_{\mu=x,y}Q_{\rm dec}(L_\mu)
 +A_{\mathrm{tile}}V+Q_t
 +A_z(L_x^2+L_y^2)\nonumber\\
 &+c_wc_\ell(k_xL_x+k_yL_y)
 +A_c(k_x+k_y+k_t+1)^2.
 \label{detail:eq:finite-select-sites}
\end{align}
For fixed $s,q,\rho,\chi$, the size-dependent depth comes from
the forward and cleanup calls to the parallel coordinate equality
tiles. The site bound is $O(N+L_x^2+L_y^2)$, including the address
strips and axis adapters, and reduces to $O(N)$ on balanced boxes.

The script \path{supplement/geometry_ledger.py} records the bounds in
\path{supplement/results/geometry_ledger.json}. It leaves
compiler constants symbolic by default. Supplying independent
bounds on the compiler and placement parameters gives numerical
site and depth bounds for those inputs.

\paragraph{The $16\times16$ Heisenberg instance.}
For $s=7$, the stored coordinate and type copies, shared intersection
flags, term flags, and boundary flags occupy distinct sites. At the
checkpoint after term-flag formation their count is
$2V+7V+V+7V+(2L+7)=4391$, as recorded in the resource ledger.
These sites alone give $Q_{\rm anci}\ge4391$ for this schedule.
In the decoder cover, $r=s_0=4$, $P=16$, and $k=4$, so $rH=4b+64$
and $X_A=4b+51$ for the equality tile side $b$. Then the full
Clifford+$T$ cover in \cref{detail:eq:finite-select-sites} becomes
\begin{align}
 L_A &= C_A(4b+66),\\
 Q_{\rm anci} &\le 2(4b+51+L_A)L_A + 256 A_{\mathrm{tile}}
       + Q_t + 512 A_z \notag\\
      &\quad + 128 c_wc_\ell +144 A_c.
\end{align}
Here $b=\max\{w_{\rm CT}(4)+2,16\}+22$ and $C_A\ge1$. The
right-hand side is a parameterized upper bound. A single numerical
upper bound requires a concrete compiler and explicit supertile,
type decoder, and boundary-adapter sizes.

The specified four-control equality tile runs three disjoint Toffolis in
parallel, each on three operands and four Selinger work qubits
(\cref{detail:app:macrocell}). Thus $w_{\rm CT}(4)\ge21$ and $b\ge45$.
Since $C_A\ge1$, the decoder contribution to the right-hand side is at
least $2(231+246)246=234{,}684$. This is the minimum decoder
contribution to the conservative cover expression under these parameter
constraints. The occupied sites depend on the compiled layout. The
direct simultaneous-storage lower bound for this schedule is $4391$.

%% file: supplement/sections/finite_compilation.tex
\section{Square-Lattice Heisenberg Benchmark}
\label{sec:finite-compilation}

\subsection{Heisenberg oracle and address padding}

The square-lattice Heisenberg model provides a benchmark for routing SELECT circuits \cite[Sec.~4.2]{HamadaSuzukiTokunaga2026Routing}. Let \(L\ge2\) be a power of two, put \(V=L^2\) data qubits on an \(L\times L\) square lattice with open boundaries, and take real \(J,B_z\) with \((J,B_z)\ne(0,0)\).  The nearest-neighbor Heisenberg Hamiltonian with a longitudinal field is
\begin{equation}
  H_{\mathrm{open}}
  =J\sum_{\langle u,v\rangle_{\mathrm{open}}}
      (X_uX_v+Y_uY_v+Z_uZ_v)
   +B_z\sum_u Z_u.
  \label{eq:heisenberg-open}
\end{equation}

Use every site \(u=(x,y)\) as an anchor and seven types:
\begin{equation}
\begin{aligned}
  \mathcal T=\{&(+x,XX),(+x,YY),(+x,ZZ),\\
               &(+y,XX),(+y,YY),(+y,ZZ),Z_{\mathrm{onsite}}\}.
\end{aligned}
\label{eq:heisenberg-types}
\end{equation}
At the boundary, \(L\) anchors have no outgoing \(+x\) bond and \(L\)
have no outgoing \(+y\) bond. Each missing bond contributes three
identity slots. Each slot contributes \(JI\) to the padded Hamiltonian,
with signed oracle action \(\operatorname{sgn}(J)I\) for \(J\ne0\).
The uniformly padded LCU therefore represents
\begin{align}
  \widetilde H&=H_{\mathrm{open}}+6JL\,I,\label{eq:heisenberg-shift}\\
  \lambda_{\mathrm{padded}}&=V(6|J|+|B_z|).\label{eq:heisenberg-normalization}
\end{align}
The address of the SELECT oracle $S$ has $a=2\log_2 L+3$ qubits, with $N=7V$
coordinate--type slots and $2^a=8V$ binary labels. The three type
qubits store the input type code $t$. Codes $t=0,\ldots,5$ select
the six bond types, and $t=6$ selects the field term. These correspond
to the seven valid types $\tau\in\{0,\ldots,6\}$. The oracle applies the
Pauli operator with the sign of its coefficient, taking the sign of a
zero coefficient to be $+1$. The unused code $t=7$ selects $+I$.

This family has $(d,s,q,\rho)=(2,7,2,1)$ in Definition~II.1 of the main article,
where $\rho$ is measured on the anchor lattice. For each bond type,
two colors separate even and odd starting coordinates along its
direction. Within a color the bonds use disjoint pairs of cells, with
control tracks confined to the pair and its shared face. One more color
covers the on-site terms, so $\chi\le13$ suffices for this schedule.
Using each signed Heisenberg term as the corresponding $P_{\bm{x},\tau}$
in Eq.~(3) of the main article gives the SELECT oracle $S$, with identity
action on unused labels.

Recover the open-grid energy by subtracting $6JL$ from the encoded
energy. The shift produces a global phase in uncontrolled evolution;
controlled evolution requires correction of the corresponding
relative phase.

To quantify the effect of padding on the LCU normalization, take
$L\ge2$ and $(J,B_z)\ne(0,0)$. The unpadded open-grid decomposition gives
\begin{align}
  \lambda_{\mathrm{open}}&=6|J|L(L-1)+|B_z|L^2,\label{eq:heisenberg-open-normalization}\\
  \frac{\lambda_{\mathrm{padded}}}{\lambda_{\mathrm{open}}}&=\frac{6|J|+|B_z|}{6|J|(1-1/L)+|B_z|}.\label{eq:heisenberg-padding-ratio}
\end{align}
The normalization ratio ranges from $1$ at $J=0$ to $L/(L-1)$
at $B_z=0$. Padding permits coordinate Hadamards and a fixed
three-qubit type state in coefficient preparation.

\subsection{Depth bounds for Heisenberg SELECT circuits}
\label{sec:heisenberg-peer}

Yoshioka \emph{et al.} reduce depth by coherently copying the binary
address to \(b\) threads, each of which traverses a block of Pauli
terms sequentially~\cite[Supplementary Fig.~22(b)]{Yoshioka2024Crossover}.
For \(M_{\rm nz}=\Theta(V)\) nonidentity terms, the address copies alone
use at least \((b-1)\lceil\log_2 M_{\rm nz}\rceil\) ancillary qubits. An \(O(V)\)
ancillary-qubit budget then allows \(b=O(V/\log V)\), so the longest
thread visits \(\Omega(\log V)\) terms in sequence. This lower bound follows from the sequential traversal within each
thread and holds for that schedule even with unrestricted connectivity.
Our nearest-neighbor dynamic circuit uses coordinate decoding and
color scheduling to achieve circuit depth $O(\log\log V)$ with
$O(V)$ reserved sites under the classical-controller model of Sec.~II-C of the main article.
The bounds refer to different execution models.

For seven types, the seven-$T$ schedule in Supplemental Sec.~S2 gives
\begin{align}
  B_{\rm SELECT}&=112L^2+28L(\log_2L-1)+196,\label{eq:Heisenberg-T-budget-value}\\
  \Tcount(S)&\le B_{\rm SELECT}.\label{eq:Heisenberg-T-budget}
\end{align}
The three terms count local conjunctions, coordinate decoding, and
type decoding, each including cleanup. The schedule retains the
boundary identity slots and their flags. Its $T$-depth is at most 18.
At $L=16$, this schedule budgets 30,212 $T$ gates. Serial unary
iteration over the 2,048 labels uses 8,188 $T$ gates
\cite{Babbush2018ElectronicSpectra}.

The generator audit in \cref{sec:heisenberg-generator-audit} checks the
Pauli action and register restoration across all 2,048 addresses. The
lower bounds in \cref{tab:heisenberg-peer} apply to the emitted gate
decompositions. The clean-ancilla indicator is the adaptation derived
in \cref{sec:indicator-comparison}.

\begin{table}[htbp]
\centering\normalsize
\caption{Logical $T$-depth for one call to the $16\times16$
open-boundary Heisenberg SELECT oracle with $J=B_z=1$ and $N=1{,}792$
slots. The first three rows are lower bounds for the emitted
schedules before routing. The last two are upper bounds for
specified constructions. The indicator uses abstract connectivity.
The coordinate-factorized circuit uses nearest-neighbor dynamics.}
\label{tab:heisenberg-peer}
\begin{tabularx}{\columnwidth}{@{}Yr@{}}
\toprule
SELECT circuit and source & $T$-depth\\
\midrule
Generated serial \cite{HamadaEtAl2026Spacetime} & $\ge 3072$\\
Generated, 32 threads \cite{Yoshioka2024Crossover,HamadaEtAl2026Spacetime}
  & $\ge 96$\\
Generated, 64 threads \cite{Yoshioka2024Crossover,HamadaEtAl2026Spacetime}
  & $\ge 48$\\
\midrule
Clean-ancilla indicator SELECT circuit, adapted from Low \emph{et al.} \cite{LowKliuchnikovSchaeffer2024Lookup}
  & $\le 30$\\
Coordinate-factorized SELECT circuit (this work) & $\le 18$\\
\bottomrule
\end{tabularx}
\end{table}

The 18-layer bound uses a common $T$ layer for the coordinate
and type decoders in each of the two passes.
This upper bound is below the lower bounds derived for the three
generator-produced schedules in \cref{tab:heisenberg-peer}.
\Cref{sec:parallel-full-word-decoder} gives the space and depth of a
parallel full-word decoder.

The coordinate schedule simultaneously stores $4{,}391$ Boolean
control registers, so $Q_{\rm anci}\ge4{,}391$ for this schedule.
The figure of 234,684 in \cref{detail:app:parameter-ledger} is a lower bound
on one term of the conservative rectangular cover expression.

\Cref{tab:heisenberg-scaling} gives the asymptotic bounds after
substituting $V$ data qubits and $8V$ labels in Zhang and Yuan's tradeoff
\cite[Theorem~4]{ZhangYuan2024Access}.

\subsection{Common layout and gate schedule}
We compile two complete Clifford+$T$ circuits for the same seven-type
open-boundary Heisenberg SELECT oracle. Both use the same address, data
positions, reserved rectangle, routing rule, and gate durations. The
coordinate circuit stores the axis and type predicates separately. It shares
the two-coordinate conjunction across the seven types at a cell. The full-word
baseline traverses a binary prefix trie, keeps the current prefix flags,
and prunes the unused type. Both compute an AND with a seven-$T$ parity
decomposition and erase a known conjunction by $X$ measurement, conditional
CZ, and reset. They both restore the address and all work sites. These
finite schedules use SWAP routing and reuse parity scratch. The
high-parallelism construction of \cref{supp:layout-details} uses separate fanout paths and
parallel equality tiles, with its own site and depth accounting.

\begin{figure}[htbp]
\centering
\includegraphics[height=151bp]{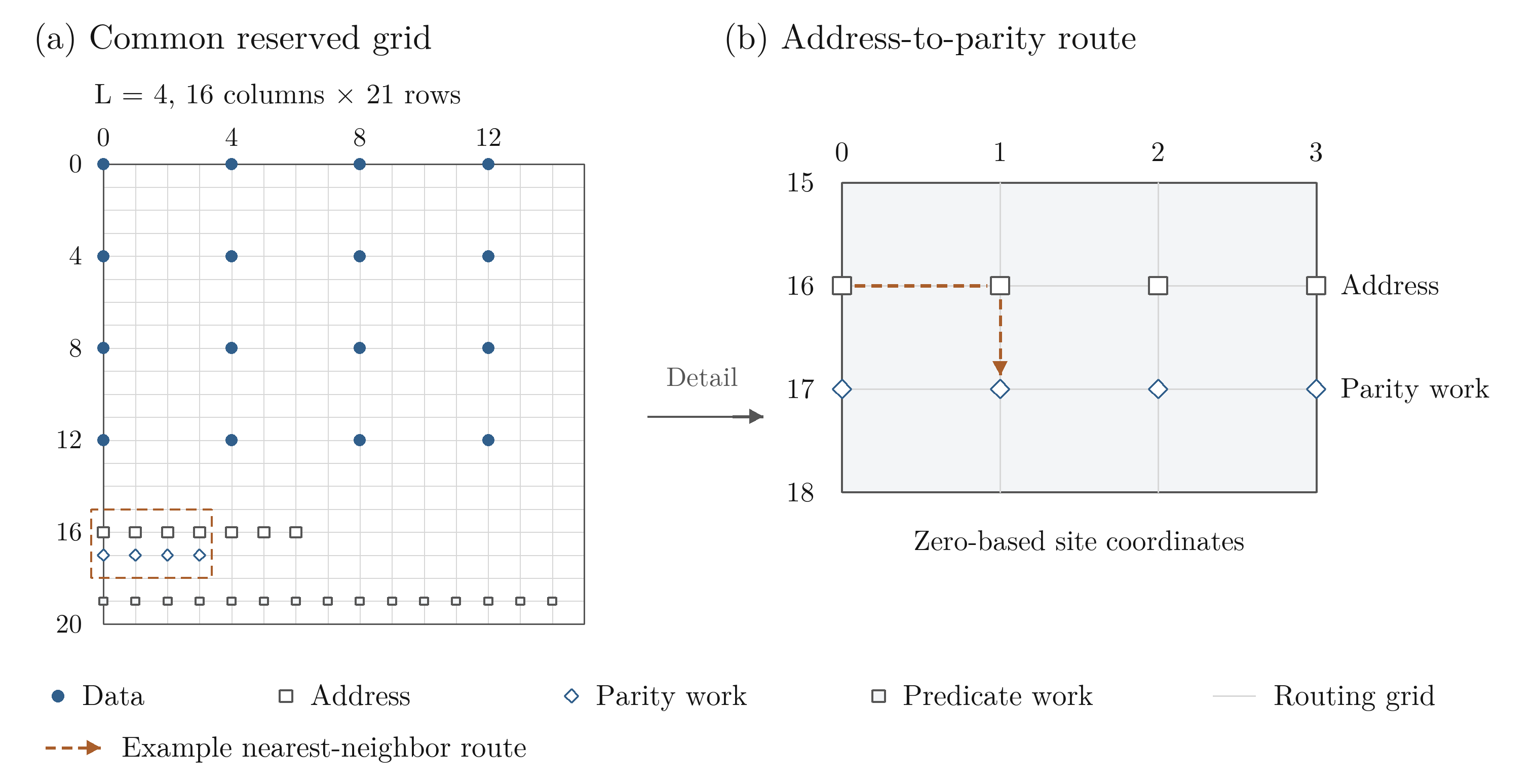}
\caption{Common reserved $L=4$ grid. Color marks data and examples of
the allocated work regions. The dashed line shows an example route
between an address site and parity work. Gray sites are available for
routing. Every actual route is determined by the endpoints in the emitted
nearest-neighbor schedule.}
\label{fig:finite-layout}
\end{figure}

For side $L$, reserve a $4L$ by $(4L+5)$ rectangle on the hardware grid.
The data qubits occupy $(4x,4y)$ for $0\le x,y<L$. The compact address
starts at the first site of row $4L$. Parity work starts at row $4L+1$,
and the predicate work starts at row $4L+3$, with successive positions
in row-major order. Each routed operation moves one operand along a
horizontal-then-vertical path until it is adjacent to the other operand.
Each SWAP is three nearest-neighbor CNOTs. Undoing the path restores
intermediate sites, including sites storing idle logical state.
\Cref{fig:finite-layout} shows the common $L=4$ placement and the first
address-to-parity route. A layer assigns each site at most one operation.
The compiler schedules each operation as early as its site dependencies
and any measurement dependency allow.

\subsection{Verification and resource accounting}
The gate generator evaluates all $8L^2$ labels and represents the selected
signed Pauli symbolically on arbitrary data. At each AND erasure it verifies
that the target is the conjunction of its current controls. For outcome $m$,
the $X$ measurement contributes $2^{-1/2}(-1)^{mab}$ on control bits $a,b$,
and the conditional CZ contributes the same sign. Thus each corrected branch
has the same input-independent scalar and returns the measured work to
$\ket{0}$. This identity holds linearly for arbitrary inputs, including
addresses entangled with data or a reference system. The seven-$T$ parity
polynomial is checked on every input triple. Restored SWAP paths preserve
all intermediate quantum states by conjugation of the routed gate.
The schedule check tests site conflicts, nearest-neighbor edges and
measurement readiness. The $L=2$ verification includes negative bond terms,
negative boundary identities and the unused type, and restores the address
and logical scratch for all labels. The $L=4$ streams and positive-coupling
ledgers for all four sizes are also included.

\begin{table}[t]
\centering\small
\caption{Full Heisenberg SELECT compilations in the common rectangular budget.
$D$ counts quantum layers including measurement, correction, and reset.
$D_T$ counts layers containing a $T$ or $T^\dagger$ in this schedule.
$Q$ is reserved ancillary sites, $Q_{\rm use}$ counts distinct ancillary
sites touched, and $QD$ is the reserved-site--depth product.}
\label{tab:finite-routed-resources}
\begin{tabular}{llrrrrrr}
\toprule
$L$ & Schedule & $D$ & $T$ count & $D_T$ & $Q$ & $Q_{\rm use}$ & $QD$\\
\midrule
2 & Coordinates & 15206 & 371 & 327 & 95 & 38 & 1444570\\
2 & Prefix & 13258 & 392 & 364 & 95 & 27 & 1259510\\
4 & Coordinates & 124788 & 1099 & 1071 & 313 & 95 & 39058644\\
4 & Prefix & 87847 & 1652 & 1444 & 313 & 81 & 27496111\\
8 & Coordinates & 1188246 & 4067 & 3541 & 1111 & 251 & 1320141306\\
8 & Prefix & 533116 & 6692 & 5764 & 1111 & 254 & 592291876\\
16 & Coordinates & 8307394 & 15603 & 13591 & 4149 & 885 & 34467377706\\
16 & Prefix & 3213579 & 26852 & 23044 & 4149 & 890 & 13333139271\\
\bottomrule
\end{tabular}
\end{table}

\begin{figure}[t]
\centering
\includegraphics[width=\columnwidth]{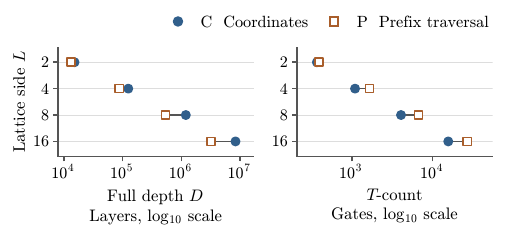}
\caption{Matched SWAP compilation of the Heisenberg SELECT oracle. C denotes
coordinate factorization and P denotes prefix traversal. Each pair shares the
same nearest-neighbor grid. Depth includes routing, measurement, corrections,
and reset. \Cref{tab:finite-routed-resources} lists the exact counts.}
\label{fig:finite-main}
\end{figure}

\Cref{tab:finite-routed-resources} shows the tradeoff for these schedules.
Coordinate sharing reduces the $T$ count at every tested size. It increases
circuit depth and the reserved-site--depth product, with extra routing for
the shared predicates. The standby capacity included in $Q$ is the same
for both schedules. The $16\times16$ coordinate circuit uses $2.59$ times as many layers
as prefix traversal and about 42\% fewer $T$ gates
(\cref{fig:finite-main}). The ledger also records CNOT/CZ counts, SWAPs,
measurement and reset counts and layers, maximum $T$-layer width, and the
peak number of potentially nonzero control registers at logical
checkpoints. That last quantity excludes transient parity and routing work.
$QD$ is a logical measure for these compilations.

For $L=16$, we backtrack one longest dependency path in each schedule
with zero extra controller delay. The path counts each quantum layer
once, even when operations from different phases overlap.
\begin{table}[t]
\centering\small
\caption{Layers on a zero-delay critical path of the $16\times16$ SWAP schedules. Routing counts CNOTs implementing SWAPs. The three phase rows count nonrouting operations. The last five rows break down a subset of the nonrouting operations.}
\label{tab:finite-path}
\begin{tabular}{lrr}
\toprule
Component & Coordinates & Prefix\\
\midrule
SWAP routing & 8262594 & 3154368 \\
Decode and form predicates & 38632 & 48511 \\
Apply controlled terms & 2362 & 3130 \\
Cleanup & 3806 & 7570 \\
Total & 8307394 & 3213579 \\
\midrule
Nonrouting CNOT & 38434 & 45230 \\
Unconditional CZ & 894 & 1210 \\
Measurements & 720 & 3734 \\
Conditional corrections & 2203 & 3836 \\
Resets & 0 & 0 \\
\bottomrule
\end{tabular}
\end{table}

Routing contributes 5,108,226 more layers on the coordinate critical
path. Its nonrouting operations offset this difference by 14,411 layers.
The full-word trie keeps the current prefix close to the address, while
the generic coordinate compiler repeatedly routes shared predicates
into the same parity workspace. In the coordinate schedule, most
routing layers on the critical path precede application of the selected
terms and belong to predicate computation. This identifies an overhead
of the horizontal-then-vertical SWAP strategy and its scratch placement.
Some resets have scheduling slack even though the emitted circuits both
perform and count them.

\paragraph{Work-placement ablation.}
At $L=4$ the SWAP coordinate reference uses a shared parity workspace.
Move the intersection flag, term flag, and four parity sites into each
data cell's existing $4\times4$ block. Keep the decoder footprint,
address, data, SWAP rule and 313-site ancillary budget. The resulting
circuit still uses 1099 $T$ gates, touches 285 rather than 95 ancillary
sites, and takes 91792 rather than 124788 layers. Prefix traversal takes
87,847 layers under the same budget. The in-cell circuit is 4.49\%
deeper than prefix traversal. This ablation isolates placement
of local control work as one source of depth in the nonoptimized reference.

\subsection{A parallel full-word decoder}
\label{sec:parallel-full-word-decoder}
A full-word XOR decoder with $M=2^a$ flags can use the Clifford+$T$
decoder of Sec.~III-B. Compute all flags, apply the controlled signed
Paulis, then run the same XOR decoder to clear the flags. Every controlled
signed Pauli is Clifford. Even serial application from the fixed flag
ports leaves the complete oracle with logical $T$-depth at most two
and a budget of $14M(a-1)$ $T$ gates. For $a=11$ this is $286720$ $T$
gates. The ordered decoder reserves $O(M^2)$ ancillary sites. This
construction supplies a lower $T$-depth \emph{upper bound} at the cost of
the decoder footprint and routing layers. For the single-site layout of
Table~III, the original columnwise route contributes $O(\sqrt N)$ layers.
For routes that bring each flag into the data square from outside
on its own vertex-disjoint path, at most $O(L)$ paths can cross the
boundary per round. Sending $L^2$ flags this way takes $\Omega(L)$
rounds. This cut argument applies to this routing interface, allowing
other approaches that compute or combine flags within the square.
A different reference point is to embed the abstract circuits using
Rosenbaum's compiler \cite{Rosenbaum2013NearestNeighbor}. Compiling a
width-$w$ circuit generically costs $O(w^2)$ sites with constant
depth overhead at the compiler's interface. For the linear-width
indicator and quadratic-width logarithmic-depth Zhang--Yuan circuits
this gives site bounds of $O(V^2)$ and $O(V^4)$, respectively, before
specializing the placement. These generic bounds are larger than the
linear budget used in the finite compilation above.

\subsection{Controller sensitivity}
\label{sec:uniform-controller-delays}
Assign unit duration to each quantum operation, including measurement
and reset. If an operation at the end of a dependency edge needs
measurement result $m$, it starts no earlier than
$t_m+1+\tau_m$, with $t_m$ the start time of that measurement. The
start time also respects the finishing times of all preceding
operations on its sites. The circuit finish time is a longest-path
calculation with these edge weights. More generally, gates, measurements
and resets can carry different durations. Parallel dependencies
contribute through a maximum.

For a reproducible sensitivity sweep, use the rectangle diameter
$\ell=8L+3$ and set all $\tau_m$ to $0$, $1$,
$\lceil\log_2(\ell+1)\rceil$, or $\ell$, in units of a quantum layer.
Charging the full diameter on each feedforward edge is a controller
scenario. Individual correction paths can be much shorter.
The count $R_\ell$ follows a longest path in the last scenario,
selecting the largest feedforward count among ties. The JSON ledger
also reports the corresponding counts in the other scenarios.

\begin{table}[htbp]
\centering
\caption{Scheduled finish times versus delay charged per measurement
dependency. $R_\ell$ counts feedforward edges on a critical path for the
diameter-delay case.}
\label{tab:finite-latency}
\begin{tabular}{llrrrrr}
\toprule
$L$ & Schedule & $0$ & $1$ & $\lceil\log_2(\ell+1)\rceil$ & $\ell$ & $R_\ell$\\
\midrule
2 & Coordinates & 15206 & 15219 & 15281 & 15600 & 25\\
2 & Prefix & 13258 & 13258 & 13258 & 13693 & 44\\
4 & Coordinates & 124788 & 124891 & 125415 & 128631 & 111\\
4 & Prefix & 87847 & 87847 & 87847 & 93342 & 212\\
8 & Coordinates & 1188246 & 1188420 & 1189758 & 1214697 & 441\\
8 & Prefix & 533116 & 533116 & 533116 & 585654 & 908\\
16 & Coordinates & 8307394 & 8308098 & 8314504 & 8520370 & 1746\\
16 & Prefix & 3213579 & 3213579 & 3213579 & 3670429 & 3836\\
\bottomrule
\end{tabular}
\end{table}

For the parallel construction, if gates, measurements and resets take
bounded time and each dependent correction acquires at most delay $\tau$,
the same dependency model gives a coarse time upper bound
$O(D_{\rm full}(1+\tau))$. For bounded, logarithmic and linear delay in
the balanced side length, its factors are respectively $O(1)$,
$O(\log L)$ and $O(L)$. This upper bound charges all layers and gives a
sensitivity envelope. The actual critical path of that parallel
construction requires a concrete compilation of its fanout and alignment
primitives. The finite results in \cref{tab:finite-latency} refer to the
SWAP-routed schedules.

\paragraph{Reproduction.}
Run the compiler \path{supplement/verification/finite_compilation.py}
with an output directory as its sole positional argument. The JSONL files record complete gate streams for
$L=2,4$. A record contains its quantum layer, opcode, site indices in
row-major coordinates, and the measurement identifier when applicable.
MX stores an $X$ outcome and conditional CZ is applied when the indexed
outcome is one. The ledger for $L=8,16$ can be regenerated without
writing the larger gate streams. Set \texttt{--emit-through} to the largest side length for which a gate stream is needed.

\begin{table}[t]
\centering\small
\caption{Asymptotic circuit depth for the seven-type Heisenberg
family on $V$ spins. The first five rows use abstract connectivity
and count logical ancillary qubits before routing. The last row
uses a local dynamic circuit and counts all reserved ancillary sites, including routing and resource-state preparation. The threaded bound is for the stated traversal and space budget. \Cref{tab:finite-routed-resources} gives the site--depth products for matched compilations.}
\label{tab:heisenberg-scaling}
\begin{tabularx}{.85\linewidth}{@{}Yrr@{}}
\toprule
SELECT circuit and source & Circuit depth & Ancillary space\\
\midrule
Babbush \emph{et al.}, serial \cite{Babbush2018ElectronicSpectra}
  & $\Theta(V)$ & $O(\log V)$\\
Full-address threaded traversal \cite{Yoshioka2024Crossover}
  & $\Omega(\log V)$ & $O(V)$\\
Clean-ancilla indicator SELECT circuit, adapted from Low \emph{et al.} \cite{LowKliuchnikovSchaeffer2024Lookup}
  & $O(\log V\log\log V)$ & $O(V)$\\
Zhang--Yuan, linear \cite{ZhangYuan2024Access}
  & $O(V\log V)$ & $\Theta(V)$\\
Zhang--Yuan, quadratic \cite{ZhangYuan2024Access}
  & $O(\log V)$ & $\Theta(V^2)$\\
Coordinate-factorized circuit (this work)
  & $O(\log\log V)$ & $O(V)$\\
\bottomrule
\end{tabularx}
\end{table}

%% file: supplement/sections/dynamic_instance.tex
\section{A fixed-port measurement-assisted instance}
\label{sec:dynamic-instance}
We instantiate the architecture on the $L=2$ seven-type Heisenberg
oracle. Data, address, decoder tiles, and local work occupy fixed ports.
The two coordinate decoders test one bit per axis. Seven tiles decode
the three-bit type in parallel. Each tile uses the Bell-linked
multi-controlled construction of Sec.~III-A. In each tile, the two
Toffolis of that construction use disjoint triples and parity work.
Across all seven tiles their $T$ and $T^\dagger$ gates occupy one layer.
The output flags are distributed in separate directional and type passes.
The circuit then forms all cell and term flags, applies the controlled
Paulis by color, and reverses the flag computation and distribution.

For this size we route fixed-port Clifford gates with Bell chains on
explicit grid paths. This specializes the Clifford interface to individual
gates. Parallel paths that intersect share the mediators in time.
A measured binary tree of remote CNOTs distributes each coordinate
or type predicate. At this size each signal has at most four destinations
in the data grid. This choice implements the measurement-assisted
distribution for the test instance. The asymptotic proof in \cref{supp:layout-details}
uses a different long-path fanout schedule to keep its depth bounded
as the number of destinations grows.

\subsection{Placement and gate operations}
The grid is $86\times43$, with zero-based coordinates and row-major
site indices. The data ports sit at $(9,22)$, $(37,22)$, $(9,33)$,
and $(37,33)$. The address occupies $(2,1)$ through $(6,1)$.
The four axis ports start at $(10,1)$, seven decoder tiles start
at column $2+12t$ with $t=0,\ldots,6$ and row 6, and the four local
work tiles start at $(8+28x,21+11y)$. Within each tile the ports
occupy eight columns and every other row. The generator records
the full site map and each gate. It finds connecting grid paths
through intermediate sites outside the designated logical ports.

A path with at least two intermediates prepares Bell pairs in place,
then joins them by Bell measurements. For an odd number of intermediates,
a three-site GHZ preparation and an $X$ measurement supply the first
pair. The two outcome parities set the endpoint Pauli corrections.
For the remote CNOT, couple the control to the left endpoint, measure
that endpoint in $Z$, and use the outcome for an $X$ on the right endpoint.
Use the right endpoint as control of a CNOT to the target, then measure
it in $X$ and apply the corresponding $Z$ to the original control.
Nearest-neighbor operations are direct. One-intermediate paths use
restored swaps. All measured sites are reset. A conditional operation
with a list of outcome identifiers executes when their XOR is one.

\subsection{Resource comparison and timing}
\begin{table}[htbp]
\centering\small
\caption{Complete scheduled circuits for the $2\times2$ instance.
$Q_{\rm touch}$ counts touched ancillary sites, $Q_{\rm ports}$
includes declared work ports, and $Q_{\rm box}$ counts ancillary
positions in each assigned rectangle as in \cref{tab:common-compiled-space}.
$Q_{\rm live}^{\rm ub}$ bounds simultaneously live work.}
\label{tab:dynamic-L2}
\begin{tabular}{lrrrrrrr}
\toprule
Schedule & $D$ & $T$ count & $D_T$ & $Q_{\rm touch}$ & $Q_{\rm ports}$ & $Q_{\rm box}$ & $Q_{\rm live}^{\rm ub}$\\
\midrule
SWAP coordinates & 15206 & 371 & 327 & 38 & 38 & 95 & 38\\
SWAP prefix & 13258 & 392 & 364 & 27 & 27 & 95 & 27\\
Measurement-assisted fixed ports & 3831 & 644 & 18 & 1026 & 1040 & 3689 & 312\\
\bottomrule
\end{tabular}
\end{table}

The measurement-assisted circuit uses 1341 measurement layers, 1341 reset layers,
and 1740 layers containing a conditional gate. Its peak $T$ layer
contains 98 gates. The circuit has smaller depth with a larger site budget. The SWAP schedules share a different budget.

For this circuit, the zero-delay, unit-delay, logarithmic-delay
and diameter-delay scenarios of \cref{sec:uniform-controller-delays} give finish times
$3831$, $4426$, $8070$ and $82826$. The last scenario charges the
diameter of the enclosing grid, 127 lattice edges, on each classical
dependency. The critical path in that scenario has 623 charged
feedforward dependencies. The first three scenarios preserve the zero-delay ordering relative to the $L=2$ SWAP circuits. The diameter scenario reverses it and uses each layout's own diameter. At zero added controller delay, the fixed-port and SWAP prefix
circuits use 3,831 and 13,258 layers on their respective 3,689- and
95-site ancillary rectangles. The shared timing laws below use the same parameters for all three schedules. These are scheduling results at unit quantum-operation
duration with the specified controller charges.

\subsection{Common controller timing laws}
\label{sec:common-controller-timing}
Replay the $L=2$ gate streams under the same classical latency parameters.
For each measurement-to-correction dependency $e$, charge
$t_{\rm proc}+\alpha d_{\rm ctrl}(e)$ in quantum-layer time units. We
take the Manhattan distance from the actual measured site to the first
site of the conditional operation as a proxy for controller distance.
For a parity of several outcomes, the operation waits until all referenced
outcomes have arrived. Quantum dependencies and phase fences retain
their original order. The Manhattan metric models a chosen controller
network.

As the shared fixed controller delay increases ($\alpha=0$), the
measurement-assisted circuit loses its initial timing advantage over
SWAP prefix traversal, the faster SWAP schedule. The crossover occurs
between $t_{\rm proc}=15.80$ and $15.81$. With $t_{\rm proc}=1$, the
same ordering change occurs between $\alpha=1.24$ and $1.25$ time
units per grid edge. These brackets
come from the compiled dependency graphs and the specified timing
parameters. They vary with layout, quantum operation durations, and
classical network architecture.

\input{supplement/sections/controller_plot}

\subsection{Verification and reproduction}
\label{sec:dynamic-verification}
The compiler emits positive and negative bond schedules with identical
ports. It checks all 32 labels, including the unused type, and verifies
the selected signed Pauli and restoration of the logical work.
It rereads the gate stream to check locality, layer conflicts, and
the availability of every referenced outcome. The companion branch
check simulates the emitted remote-CNOT primitive on paths of two to
nine sites, checks identical corrected branch scalars across all four
input columns, and verifies the Bell-linked type equality on all
control, target and measurement bits. For a Bell swap, outcomes $(z,x)$ extend the pair and add endpoint
Paulis $X^x Z^z$ up to a global phase. Inductively, each swap adds its
bits to the cumulative parities. Each Bell-measurement branch contributes
a factor of modulus $1/2$ that is independent of the data inputs.
The three-site seed for an odd path gives an additional one-bit
$Z$ correction and an input-independent measurement factor.
Correct the two endpoint parities before coupling the pair to data.
The remote CNOT then contributes two one-bit outcomes whose corrected
map is the desired CNOT times an input-independent scalar. The measured
qubits are reset, and every routed gate returns the logical state to
its original ports. Thus composition with the next scheduled operation
preserves $C_mK_m=\gamma_m U$, even on entangled logical inputs. This verification combines gate-stream checks with
analytic primitive composition, including the seven-$T$ parity identity.
The streams and Python scripts are in the accompanying source archive.

\subsection{Two-bit decoders and crossing long-path fanout}
\label{sec:crossing-fanout-instance}
At $L=4$ we compile the complete single-site $\SELECT_X$ task of
Table~III. Each coordinate has two bits. Eight fixed-port equality
tiles compute the ordered row and column flags in parallel in one
$T$ layer. CNOTs distribute and clear the decoder inputs. Four
44-edge row spines and four 40-edge column spines connect the axis
flags to the 16 cells. The four spines in each direction are
vertex-disjoint. The two directions reuse 12 crossing sites in
separate time windows. Within each cell a Toffoli combines the two
incoming flags, followed by the controlled $X$. Reversing flags,
distribution and decode restores the original address and workspace.

Port coordinates are zero based. The address starts at $(4,2)$
and the data at $(43+12x,34+12y)$. The ordered row outputs are
$(29,30+12y)$ and the ordered column outputs are $(40+12x,27)$.
The fanout attachment ports are $(38+12x,31+12y)$ for rows and
$(41+12x,32+12y)$ for columns. The gate stream includes all return
and cleanup operations. The $L=4$ experiment uses long-path
fanout and fixed-port equality tiles for the single-site oracle.
Seven-type Heisenberg uses the separate $L=2$ experiment above.

Hadamards prepare the even-indexed helpers on each spine. The
odd-indexed sites collect neighboring $ZZ$ checks in two CNOT
layers. For syndrome-prefix parity $p_j$ and injection outcome $m$,
helper $j$ carries $x\oplus m\oplus p_j$ on source branch $x$.
Each used helper receives $X^{m\oplus p_j}$ before controlling its
attachment. An $X$ measurement on the remaining helpers produces
a phase whose $x$ dependence is canceled by a $Z$ on the source
conditioned on the outcome parity. Uncorrected offsets on unused
helpers contribute a phase that is the same for every logical
input amplitude for a fixed complete record $\boldsymbol m$. It
enters only the branch scalar $\gamma_{\boldsymbol m}$. The corrected branch therefore implements the XOR fanout times an input-independent
scalar for arbitrary source and target states.

Both directions use the same crossing sites in different windows.
Each window finishes the source corrections and resets its measured
sites before the next begins. The ordered source flags and the
stored copies lie outside the other direction's spine. Local
conjunctions use these copies without changing them. After applying
the controlled $X$, the schedule uncomputes the conjunctions, clears
the copies by XOR fanout in reverse order, and clears the source flags
with the same decoder. Composing the corrected primitive maps, as
in \cref{sec:dynamic-verification}, preserves their input-independent scalar factors on
superpositions and entangled inputs.

The symbolic check covers all 16 coordinate labels, the selected
operation, and logical register restoration. A separate gate-level
test exhausts the measurement records of an emitted two-target
primitive with arbitrary basis values at the targets. The full
gate stream is scanned for locality, readiness of corrections,
and reset of each spine site, including all 12 crossings, at the
end of each forward and cleanup window. Branch correctness of
the full schedule follows from the primitive identities and the
composition argument.

\begin{table}[htbp]
\centering\small
\caption{Compiled fixed-port $4\times4$ single-site selection.
Layer counts include preparation, measurement, correction, reset and cleanup.}
\label{tab:L4-core}
\begin{tabular}{lr}
\toprule
Quantity & Value\\
\midrule
Total circuit layers & 837\\
$T$ gates / scheduled $T$ layers / peak $T$ width & 336 / 4 / 112\\
Measurement / conditional-gate / reset layers & 530 / 474 / 530\\
Reserved / touched ancillary sites & 1519 / 1519\\
Peak live-work upper bound & 724\\
\bottomrule
\end{tabular}
\end{table}

The 1519 reserved ancillary sites comprise 56 decoder and output
ports, 332 spine sites, 112 local ports, and 1019 additional route
sites. These four sets are disjoint. Within the last set, the route
ledger attributes 436 sites to local conjunction compilation, 317
to address copies and returns, 232 to ordered output access, 48 to
other equality-tile Clifford operations, and 16 to controlled data
operations. These usage sets overlap when stages reuse sites. This
finite placement puts the decoder
outputs directly at their ordered axis ports, avoiding a separate
generic alignment square in the small grid. The clearing passes
reuse those same resources. The conservative live-work upper bound
tracks occupancy from first touch to reset or circuit end. It can
exceed the simultaneously stored logical controls. The $L=16$
geometric cover in \cref{detail:app:parameter-ledger} refers to the general layout.
For a stalled circuit that waits for its next $T$ layer, sustaining
the ideal gate schedule requires up to 112 injected states ready
for a single layer here and up to 98 in the $L=2$ measurement-assisted instance.
The site metric covers logical circuit work. Factory sites and
physical error-correction cycles depend on a chosen implementation.

%% file: supplement/sections/controller_plot.tex
\begin{figure}[htbp]
\centering
\includegraphics[height=152bp]{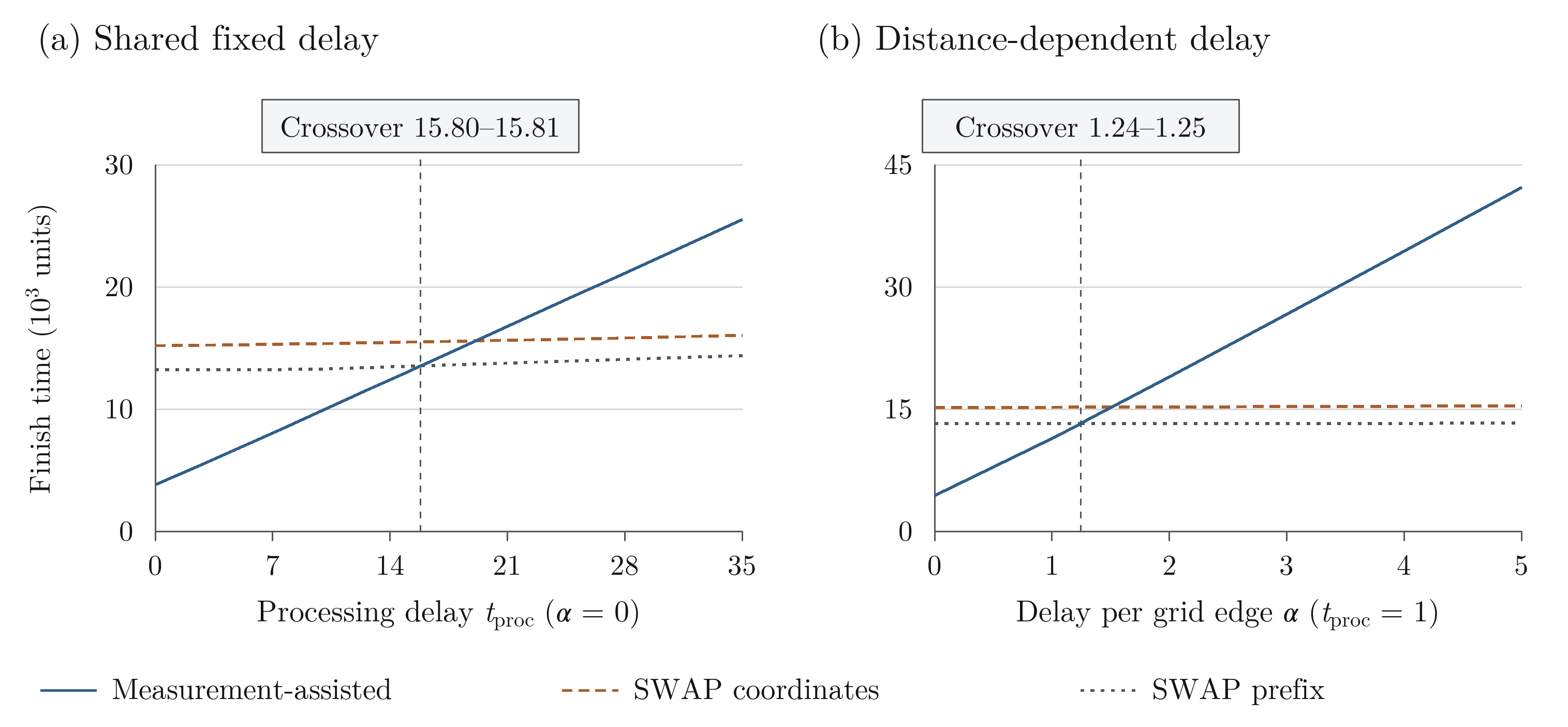}
\caption{Common timing parameters for the three compiled $L=2$ schedules.
Dashed lines mark crossover brackets for these compiled layouts, unit quantum-operation durations, and the stated controller timing laws. The panels use different vertical scales. \texttt{controller\_latency.json} gives all values.}
\end{figure}

%% file: supplement/sections/matched_compilation.tex
\section{Matched single-site compilation and common spatial metrics}
\label{sec:matched-single-site}
We compile the same $4\times4$ single-site $\SELECT_X$ mapping in
two ways on the $83\times78$ nearest-neighbor grid of \cref{sec:crossing-fanout-instance}.
The four quantum address inputs and the sixteen data ports have
identical coordinates. Both schedules can use the entire grid, the
same path-finding rule and local gates, Bell-chain remote CNOTs,
and the same eight measured XOR spines. Both restore all work.
We count the union of both streams' declared ancillary ports and
visited sites as $Q_{\rm pool}$. This union is tallied after compilation.
Both compilers can route on the full grid, whose rectangle contains
$6454$ ancillary positions. Work ports may differ within the grid.

The coordinate schedule sends one decoded predicate per row or
column. Cell-local full-word comparison sends the raw address bits to
each cell. For each coordinate bit, it copies the original input
into four spine sources, runs those spines in parallel, then
clears the sources. The two bits along a given axis use opposite
sides of the same spines as attachment ports in separate windows.
Each cell computes two partial comparisons in parallel and
combines them with a third Toffoli to select its data qubit.
It reverses both comparisons and uses the same broadcasts to
clear the address copies. All Toffoli groups use the same
seven-$T$ decomposition as \cref{sec:crossing-fanout-instance}. This cell-local schedule
compares the complete four-bit word at each cell.

\begin{table}[htbp]
\centering\small
\caption{Same-task, shared-layout $4\times4$ resource counts from the
two compiled schedules. Depth includes routing, resource preparation,
measurement, correction, reset and cleanup. $Q_{\rm pool}=2206$ counts
the ancillary sites visited or designated by either compiled stream.
Both schedules route on the full grid with $6454$ ancillary positions.}
\label{tab:matched4}
\begin{tabular}{lrr}
\toprule
Quantity & Coordinates & \shortstack{Cell-local full-word\\comparison}\\
\midrule
Quantum layers $D$ & 837 & 1608\\
$T$-count / scheduled $T$ layers & 336 / 4 & 672 / 4\\
Measurement / conditional-gate / reset layers & 530 / 474 / 530 & 733 / 619 / 733\\
Touched / port-and-route ancillary sites & 1519 / 1519 & 1700 / 1700\\
Peak live-work upper bound & 724 & 904\\
$Q_{\rm pool}D$ & 1846422 & 3547248\\
\bottomrule
\end{tabular}
\end{table}

\begin{figure}[t]
\centering
\includegraphics[width=\columnwidth]{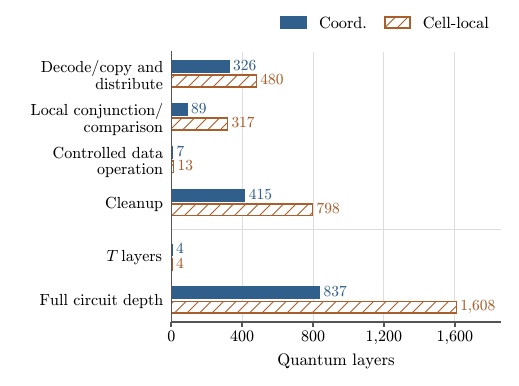}
\caption{Matched $4\times4$ single-site compilation on a common measurement-assisted
grid. The four stages sum to the full circuit depth. \Cref{tab:matched4} gives the ancillary-site counts.}
\label{fig:matched-depth-main}
\end{figure}

\Cref{tab:matched4} holds the available hardware geometry and
transport primitives fixed. Predicate sharing halves the $T$
count while both schedules use four $T$ layers. Depth is 48\%
lower in the coordinate schedule. The coordinate circuit uses 326
layers for decoding and sending the flags, then 89 layers for
local conjunctions. The cell-local full-word circuit uses 480 layers to
copy and distribute the address bits and 317 for the comparisons.
Cleanup takes 415 and 798 layers, respectively. Of the 771 layers
saved, 383 come from cleanup and 228 from local comparison
(\cref{fig:matched-depth-main}). The schedules use
phase fences at these stage boundaries. Both communication and
repeated local comparisons therefore contribute to the gap.
The results establish a concrete advantage for these
implementations and this access pattern.

We replay both circuits with unit-duration quantum operations,
using the same controller law $t_{\rm proc}+\alpha d_{\rm ctrl}$
as \cref{sec:common-controller-timing}. At zero additional delay the finish times are 837
and 1608. With unit fixed delay they are 921 and 1833. At fixed
delay 15 they are 2451 and 5097. With $t_{\rm proc}=\alpha=1$
and Manhattan distance they are 3053 and 9126. The model
and placements determine these times. The Heisenberg crossover
in \cref{sec:common-controller-timing} refers to a separate comparison.

\subsection{Comparable footprints for finite compiled schedules}
We use three distinct space measures. $Q_{\rm touch}$ counts
ancillary sites on which a gate, measurement or reset acts.
$Q_{\rm ports}$ adds all explicitly designated logical work ports,
including idle ones. $Q_{\rm box}$ counts every ancillary position in
the compiler's assigned rectangular enclosure. All exclude data and
input address sites. The SWAP compilers designate their work locations
when they are used and reserve the entire assigned rectangle for both
schedules. The measured compiler also tracks reserved but untouched
ports. The matched experiment shares the full routing rectangle. Its post-compilation pool is a union of the two compiled footprints.
Peak live-work is separate from all three footprints.

\begin{table}[htbp]
\centering\small
\caption{Circuit depth and uniform space measures for compiled layouts.
The SWAP rows use the Heisenberg oracle. The final two use the
single-site oracle. Negative-bond test variants are listed in the ledger.}
\label{tab:common-compiled-space}
\begin{tabular}{lrrrr}
\toprule
Schedule & $D$ & $Q_{\rm touch}$ & $Q_{\rm ports}$ & $Q_{\rm box}$\\
\midrule
SWAP coordinates, $L=2$ & 15206 & 38 & 38 & 95\\
SWAP prefix, $L=2$ & 13258 & 27 & 27 & 95\\
SWAP coordinates, $L=4$ & 124788 & 95 & 95 & 313\\
SWAP prefix, $L=4$ & 87847 & 81 & 81 & 313\\
SWAP coordinates, $L=8$ & 1188246 & 251 & 251 & 1111\\
SWAP prefix, $L=8$ & 533116 & 254 & 254 & 1111\\
SWAP coordinates, $L=16$ & 8307394 & 885 & 885 & 4149\\
SWAP prefix, $L=16$ & 3213579 & 890 & 890 & 4149\\
SWAP local work, $L=4$ & 91792 & 285 & 285 & 313\\
Measurement-assisted fixed ports, $L=2$ & 3831 & 1026 & 1040 & 3689\\
\midrule
Matched coordinates, $L=4$ & 837 & 1519 & 1519 & 6454\\
Cell-local full word, $L=4$ & 1608 & 1700 & 1700 & 6454\\
\bottomrule
\end{tabular}
\end{table}

For example, in the $L=2$ Heisenberg comparison the measurement-assisted circuit
uses 1040 sites by the port-union convention and 3689 by the enclosure
convention. SWAP prefix traversal uses 27 and 95, respectively.
Charging both complete enclosures, the measurement-assisted circuit is $3.46$
times shallower and its $Q_{\rm box}D$ is about $11.22$ times as large.
Use the same space convention when forming a ratio. The separate
$L=16$ theoretical schedule in \cref{detail:app:parameter-ledger} simultaneously stores 4391
control registers. Its 234684 figure bounds a term of a conservative
upper-bound expression for the decoder cover. The compiled SWAP
capacity of 4149 belongs to the $L=16$ rows of \cref{tab:common-compiled-space}.

\subsection{Verification and design implications}
The two streams are checked for all 16 address labels and
restoration of the logical registers. Both use the corrected
branch identities for the same remote CNOT and spine fanout
primitives described in \cref{sec:dynamic-instance}. The cell-local full-word stream also passes
the gate-level locality, layer conflict, and correction-readiness
checks and verifies spine resets at the end of each bit-distribution window. Its ledger records the usable pool, scheduled resources,
and timing replays.

Under repeated row and column structure, the shared predicates
can reduce both classical dependencies and repeated $T$ gates
when dedicated lanes are available. With generic SWAP routing,
the Heisenberg schedules instead show that reduced $T$ count
can coexist with larger complete depth. Compare candidates
under a common reserved capacity, both timing and layer
metrics, and the actual control placement.

%% file: supplement/sections/walk_proofs.tex
\section{Block Encoding and Energy Estimation}
\label{supp:walk-proofs}

\subsection{Block encoding and PREPARE costs}
The compiled depths in \cref{sec:finite-compilation} cover one SELECT oracle call. A Heisenberg walk
step also requires coefficient preparation, its inverse, and a
reflection. We now account for these operations.
Write $H=\sum_{j\in\mathcal J_P}\alpha_j\bar P_j$, where
$\bar P_j$ is an unsigned Pauli string, possibly the identity, and the real
coefficient $\alpha_j$ carries the sign. The set
$\mathcal J_P\subseteq\{0,1\}^a$ contains the valid coordinate--type
labels. Let
$\lambda=\sum_j|\alpha_j|>0$ and define
\begin{align}
 A\ket{0^a}&=\lambda^{-1/2}\sum_{j\in\mathcal J_P}\sqrt{|\alpha_j|}\ket j,
 \label{eq:prepare-a}\\
 S&=\sum_{j\in\mathcal J_P}\proj j\otimes\eta_j\bar P_j
       +\sum_{j\notin\mathcal J_P}\proj j\otimes I,
 \label{eq:signed-select}
\end{align}
where $\eta_j=\operatorname{sgn}(\alpha_j)$ for nonzero coefficients and
$\eta_j=1$ otherwise. Zero coefficients have zero prepared amplitude;
identity-padded slots may carry the known scalar shift. Thus $S$ is a
Hermitian unitary, including on unused strings. Conjugating $S$ by
$A\otimes I$ gives a Hermitian unitary with the desired block,
\begin{align}
  &U_H=(A^\dagger\otimes I)S(A\otimes I),\label{eq:block-unitary}\\
  &(\bra{0^a}\otimes I)U_H(\ket{0^a}\otimes I)=H/\lambda.\label{eq:block-identity}
\end{align}
Summing $|\alpha_j|\eta_j\bar P_j/\lambda$ gives the normalized block.
For the padded Heisenberg instance, $H=\widetilde H$ and $\bar P_j=I$
on a missing-bond slot with coefficient $J$. The SELECT oracle thus
applies $\operatorname{sgn}(J)I$ on that slot when $J\ne0$, as in
\cref{eq:heisenberg-shift}.

For the Heisenberg model, with \(\beta_H=6|J|+|B_z|\), the required type state is
\begin{equation}
  \ket{\psi_{\mathrm{type}}}
  =\frac{
      \sqrt{|J|}\sum_{\tau=0}^{5}\ket{\tau}
      +\sqrt{|B_z|}\ket{6}
    }{\sqrt{\beta_H}}.
  \label{eq:heisenberg-type-state}
\end{equation}
Choose $A=A_{\rm coord}\otimes A_{\rm type}$ with coordinate Hadamards
and $A_{\rm type}\ket{0^3}=\ket{\psi_{\rm type}}$. At fixed precision,
type preparation costs are independent of $V$.

Let $\mathcal P_A$ denote the resources of one clean PREPARE call to $A$.
\begin{align}
  \mathcal P_A^{\rm rot}&=(d_A^{\rm rot},q_A^{\rm rot}),\label{eq:prepare-rot-profile}\\
  \mathcal P_A^{\rm CT}&=(d_A^{\rm CT},\mathcal T_A^{\rm count},\mathcal T_A^{\rm depth},q_A^{\rm CT}),\label{eq:prepare-ct-profile}
\end{align}
The CT profile records circuit depth, $T$-count, $T$-depth, and reserved
sites for the type unitary and coordinate Hadamards together. Reversing
the gate sequence and taking adjoints gives $A^\dagger$ at the same cost.
\begin{corollary}[Heisenberg block encoding]
\label[corollary]{thm:block-encoding}\label[corollary]{cor:heisenberg}
On a balanced lattice, a clean implementation of $A$ and its actual
logical adjoint gives
\begin{align}
 \Dfull^{\rm CT}&=O(\log\log V)+2d_A^{\rm CT},\\
  \Tcount^{\rm CT}&=O(V)+2\mathcal T_A^{\rm count},\label{eq:heisenberg-ct-count-sites}\\
 \Tdepth^{\rm CT}&=O(1)+2\mathcal T_A^{\rm depth},\\
  \Qanci^{\rm CT}&=O(V+q_A^{\rm CT}),\label{eq:heisenberg-ct-depth}\\
 \Dfull^{\rm rot}&=O(1)+2d_A^{\rm rot},\\
  \Qanci^{\rm rot}&=O(V+q_A^{\rm rot}).\label{eq:heisenberg-native}
\end{align}
With arbitrary single-qubit gates, the fixed-size type unitary can be implemented exactly.
For generic real coefficient ratios, Clifford+$T$ instead uses a
synthesized unitary $\widetilde A$ and its actual adjoint. If
$\|\widetilde A-A\|\le\epsilon_A$ and
$\|\widetilde S-S\|\le\delta_S$, then
\begin{equation}
 \|\widetilde U_H-U_H\|\le2\epsilon_A+\delta_S.
 \label{eq:block-error}
\end{equation}
When $S$ is exact, the implemented $\widetilde U_H$ remains Hermitian.
\end{corollary}
\begin{proof}
Compose the preparation circuit, the SELECT oracle, and the adjoint
of preparation. Count the union of their reserved sites and add the
depths and \(T\) resources of the sequential stages. In the error
estimate, insert and subtract $\widetilde A^\dagger S\widetilde A$.
The unitary factors have norm one, so each preparation term contributes
at most $\epsilon_A$. Replacing $S$ with $\widetilde S$ contributes
at most $\delta_S$.
\end{proof}
With exact $S$, the
unnormalized block error is at most $2\lambda\epsilon_A$. Synthesizing
the fixed number of type rotations costs $O(\log(1/\epsilon_A))$
\cite{RossSelinger2016Approximation}.

\subsection{Controlled SELECT oracle, reflection, and walk}
\label{sec:controlled-walk-interface}
Let $\Pi=\proj{0^a}\otimes I$ and define
\begin{align}
  R_0&=I-2\proj{0^a},\label{eq:address-reflection}\\
  R_\Pi&=2\Pi-I=-(R_0\otimes I),\label{eq:block-reflection}\\
  W&=R_\Pi U_H.\label{eq:qubitization-walk}
\end{align}
Write $\mathsf C_c(U)=\proj0_c\otimes I+\proj1_c\otimes U$.
To control the SELECT oracle, add the external control to the Pauli
operations and run the decoder circuit unconditionally.
\begin{proposition}[Controlled SELECT oracle with ancilla cleanup]
\label[proposition]{prop:controlled-select}
Execute coordinate/type decoding, distribution, and cleanup
unconditionally. Distribute an unchanged external control $c$ to
dedicated stored copies $c_j$ and compute $g_j=h_j\wedge c_j$.
Use $g_j$ for the controlled Pauli and its sign, then clear $g_j$, the
control copies, and the original flags. This implements
$\mathsf C_c(S)$ in each corrected measurement branch, including on unused labels, with
\begin{align}
  \Delta\Tcount&\le14N,\label{eq:controlled-select-t-count}\\
  \Delta\Tdepth&=O(s),\label{eq:controlled-select-t-depth}\\
  \Delta\Dfull&=O(1),\label{eq:controlled-select-depth}\\
  \Delta\Qanci&=O(N).\label{eq:controlled-select-extra}
\end{align}
\end{proposition}
\begin{proof}
One Toffoli computes and one clears each $g_j$, costing $14N$ $T$ gates
in the seven-$T$ convention. Dedicated buses avoid live data and flags,
with the storage and reset conditions in \cref{detail:app:supertile}.
The $s$ types run in separate subrounds and the support coloring is
unchanged. For $c=0$ the local action is identity; for $c=1$ it is $S$,
including signed identity blocks. The controlled operations preserve all predicates, so repeating the
XOR oracles clears the flags even on entangled inputs.
Composing the corrected operators of Definition~II.3, every joint branch is
$\gamma_m\mathsf C_c(S)$ with $\gamma_m$ independent of control,
address, and data. No record reveals the external control.
\end{proof}
The preparation need not be controlled:
\begin{equation}
 \mathsf C_c(U_H)=(I_c\otimes A^\dagger\otimes I)
 \mathsf C_c(S)(I_c\otimes A\otimes I).
 \label{eq:controlled-sandwich}
\end{equation}
Use the same $\widetilde A$ and its actual adjoint for synthesis, so
the zero-control branch cancels exactly. The error bound
\cref{eq:block-error} is unchanged by taking a controlled direct sum.

Implement $\mathsf C_c(R_0)$ by phase kickback from a clean $\ket-$
target and an $(a+1)$-controlled $X$, with negated address controls.
Restore the address and target. Then
\begin{align}
  \mathsf C_c(R_\Pi)&=Z_c\mathsf C_c(R_0),\label{eq:controlled-reflection}\\
  \mathsf C_c(W)&=\mathsf C_c(R_\Pi)\mathsf C_c(U_H).\label{eq:controlled-reflection-walk}
\end{align}
For $a\ge2$, the fixed-port MCT construction of Lemma~III.4 in the main article gives at most $7a$ $T$ gates, one
$T$ layer, $O(\log a)$ circuit depth, and $O((a+1)^2)$ sites for this
controlled reflection. With arbitrary single-qubit gates, the reflection has constant circuit depth and
$O((a+1)^2\log^2(a+3))$ sites. For $a=0$, $R_\Pi=I$; for $a=1$,
its controlled version is CZ. Thus one controlled walk has the same
leading depth/site orders as a block-encoding call and
\begin{equation}
 \Tcount(\mathsf C_c(W))\le\Tcount(S)+14N+2\mathcal T_A^{\rm count}+7a\quad(a\ge2).
 \label{eq:controlled-walk-count}
\end{equation}
Omitting $Z_c$ yields $\mathsf C_c(-W)=Z_c\mathsf C_c(W)$.
The phase inferred by phase estimation then shifts by $\pi$ modulo $2\pi$.

\subsection{Type-state synthesis for repeated walk calls}
\label{sec:type-state-synthesis}
Use the PREPARE resources $d_A^{\rm CT}$, $\mathcal T_A^{\rm count}$,
and $\mathcal T_A^{\rm depth}$. Coordinate Hadamards add at most one
layer to the depth of type preparation. The $T$-count and $T$-depth
come entirely from $A_{\rm type}$.

Consider an algorithm using $m\ge1$ walk calls, their inverses, or their
controlled versions, interspersed with exact unitaries. With an exact
signed Pauli SELECT oracle and a single synthesized type unitary satisfying
$\norm{\widetilde A_{\mathrm{type}}-A_{\mathrm{type}}}\le\epsilon$,
each call differs from its ideal counterpart by at most $2\epsilon$.
Inserting and subtracting one factor at a time gives
\begin{equation}
 \left\|\widetilde V_m\cdots\widetilde V_1-V_m\cdots V_1\right\|
 \le\sum_{r=1}^m\norm{\widetilde V_r-V_r}
 \le2m\epsilon.
 \label{eq:walk-telescope}
\end{equation}
Consequently, an oracle-error budget $0<\delta_{\mathrm{oracle}}<1$ is
met by $\epsilon\le\delta_{\mathrm{oracle}}/(2m)$. For the constant-size type-state synthesis used here, this gives the
upper bounds
\begin{flalign}
 &\max\{d_A^{\rm CT},\mathcal T_A^{\rm count},\mathcal T_A^{\rm depth}\}
 =O\!\left(\log\frac{m}{\delta_{\mathrm{oracle}}}\right),&&\label{eq:heisenberg-manycall-type}\\
 &\Dfull^{\mathrm{CT}}(\mathsf C_c(W))
 =O\!\left(\log\log V+\log\frac{m}{\delta_{\mathrm{oracle}}}\right).&&\label{eq:heisenberg-manycall-depth}
\end{flalign}
These synthesis bounds apply to the preparation circuit used here. Ancillary sites stay
$O(V)$ for fixed-size type work and a reusable control bus.

In the qubitization invariant subspace for the target eigenstate,
the walk phase $\theta$ gives $E=\lambda\cos\theta-6JL$
\cite{LowChuang2019Qubitization}. Phase estimation at angular precision
$O(\Delta E/\lambda)$ takes $O(\lambda/\Delta E)$ controlled walks at
constant success probability \cite{CleveEtAl1998QuantumAlgorithms}.
The median over independent runs at the same target energy gives
\begin{equation}
  m=O\!\left(\frac{\lambda}{\Delta E}\log\frac{1}{p_{\rm alg}}\right)\label{eq:energy-query-scaling}
\end{equation}
for $0<\Delta E\le\lambda$ and $0<p_{\rm alg}\le1/2$. At fixed nonzero
coefficient scale, absolute resolution, and confidence, $m=O(V)$.
The type synthesis then adds the $O(\log(V/\delta_{\rm oracle}))$ term
in \cref{eq:heisenberg-manycall-depth}. Exact fixed-size Clifford+$T$
type preparation gives $O(\log\log V)$ depth per controlled walk.
\paragraph{Exact type preparation at equal weights.}
For an exact special case at $J=B_z=1$, assigning unit weight to the
existing unused identity label gives uniform amplitudes on eight types,
preparable with three Hadamards in one layer. This changes the normalization
from $7V$ to $8V$ and the scalar shift from $6L$ to $6L+V$. The SELECT oracle and its SELECT-only benchmarks are unchanged. For a common target Hamiltonian, subtract the new scalar shift and use the larger normalization in the precision-based query bound. For site-dependent couplings, the signed
local operators still fit the spatial SELECT interface. The coefficient
register may require joint preparation over position and type, with a
cost dependent on coefficient structure. Comparing with local Trotter
formulas would require a common simulation time and error tolerance.

Input preparation and the inverse Fourier transform have separate
resource and error budgets.